\documentclass[letterpaper]{article}

\usepackage[T1]{fontenc}
\usepackage[margin=1in]{geometry}
\usepackage{setspace}
\usepackage{authblk}

\usepackage{amsmath,amssymb}
\usepackage{graphicx}
\usepackage{booktabs}
\usepackage{array}
\usepackage{longtable}
\usepackage{xcolor}

\usepackage{url}
\usepackage{fvextra}

\newcommand{\captionfontfamily}{bch}
\newcommand{\captionfontsize}{\small}
\usepackage{caption}
\DeclareCaptionFont{captionface}{\fontfamily{\captionfontfamily}\selectfont}
\DeclareCaptionFont{captionsize}{\captionfontsize}
\usepackage[style=chem-acs,autocite=superscript]{biblatex}
\usepackage[hidelinks]{hyperref}
\let\cite\autocite

\newcommand{\sectionintroduction}{\section{Introduction}}
\newcommand{\sectionresults}{\section{Results}}
\newcommand{\sectiondiscussion}{\section{Discussion}}
\newcommand{\papersubsection}[1]{\subsection{#1}}
\newcommand{\methodsref}{Methods, Supplementary Sections~\ref{sec:datasets} to~\ref{sec:evaluation}}
\newcommand{\supptextref}[1]{Supplementary Section~\ref{#1}}
\newcommand{\suppgroup}[1]{}
\newcommand{\suppsection}[2]{\section{#1}\label{#2}}
\newcommand{\suppsubsection}[1]{\subsection{#1}}

\newcommand{\papertitle}{Language models infer atomic structures from multimodal characterization data}

\title{\papertitle}

\author[1]{Charles Rhys Campbell}
\author[1,3]{Akshaya Ajith}
\author[1]{Anuj Waje}
\author[1]{Jaehyung Lee}
\author[1,2]{Kamal Choudhary\thanks{Corresponding author: kchoudh2@jh.edu}}

\affil[1]{Department of Materials Science and Engineering,
Whiting School of Engineering, Johns Hopkins University,
Baltimore, Maryland 21218, United States}

\affil[2]{Department of Electrical and Computer Engineering,
Whiting School of Engineering, Johns Hopkins University,
Baltimore, Maryland 21218, United States}

\affil[3]{Department of Computer Science,
Whiting School of Engineering, Johns Hopkins University,
Baltimore, Maryland 21218, United States}

\date{}

\begin{document}

\maketitle

\begin{abstract}
Autonomous laboratories must determine the crystal structure of new materials from characterization data. We introduce CharacterizationBench, which pairs crystal structures with eight types of simulated measurements spanning diffraction, microscopy and spectroscopy, and we fine-tune 14 language and vision-language models, from 270 million to 14 billion parameters, to generate complete structures. Across 528 fine-tuning runs, we establish that knowing the space group raises the fraction of correctly predicted structures by a median of 17 percentage points, more than five times the gain from any measurement, among which X-ray diffraction and electron microscopy help most. Larger models reconstruct structures more accurately, and measurements given as images or as text perform alike. These results identify which measurements most constrain structure generation and set baselines for autonomous structure determination.

\end{abstract}

\newpage

\addtocontents{toc}{\protect\setcounter{tocdepth}{-10}}
\sectionintroduction
Computational simulation lets us investigate the properties and characteristics of materials before they are made in a laboratory \cite{Schmidt2024Alexandria,BarrosLuque2026OMat24}. At present, more materials are simulated computationally than are investigated experimentally, and automated laboratories have been proposed so that experimental investigation can keep pace with simulation \cite{Szymanski2023ALab}. For automated laboratories to work as intended, artificial intelligence needs to competently plan experiments, operate laboratory mechatronics, and interpret experimental results \cite{Szymanski2023ALab,Boiko2023Coscientist}. A critical component of interpreting experimental results is accurately and expediently determining the crystal structure of newly synthesized materials \cite{Szymanski2023ALab,Kusne2020CAMEO,meredig2013hybrid}. A variety of generative approaches and model architectures have been developed for crystal structure prediction (CSP) \cite{xie2022cdvae,jiao2023diffcsp,miller2024flowmm,zeni2025mattergen,antunes_crystal_2024}.
One such approach formulates CSP as a natural language problem \cite{gruver2024finetuned,antunes_crystal_2024,choudhary2024atomgpt}.
Information about the target crystal, such as its stoichiometry or a diffraction pattern, is encoded in natural language and given to the model as input, and subsequently the model is instructed to output its best guess of the true crystal structure \cite{choudhary2024atomgpt,choudhary2025diffractgpt,choudhary_microscopygpt_2025,abel_ramangpt_2026}.
This formulation treats a model as though the model has beliefs about the world (here the inputted information) and desires to be fulfilled (here the desire to uncover the true crystal structure) \cite{dennett1988intentional}. Formulating CSP as a task for language models may aid its integration with experimental planning by expressing crystal structure hypotheses, experimental observations, and laboratory instructions within a common textual medium \cite{choudhary2025diffractgpt,choudhary_microscopygpt_2025,Boiko2023Coscientist}.
This common medium could allow what a model learns in CSP training to inform the selection of measurements that distinguish between plausible structures, which we do not test here.

\begin{figure}[htbp]
\centering
\includegraphics[width=16cm]{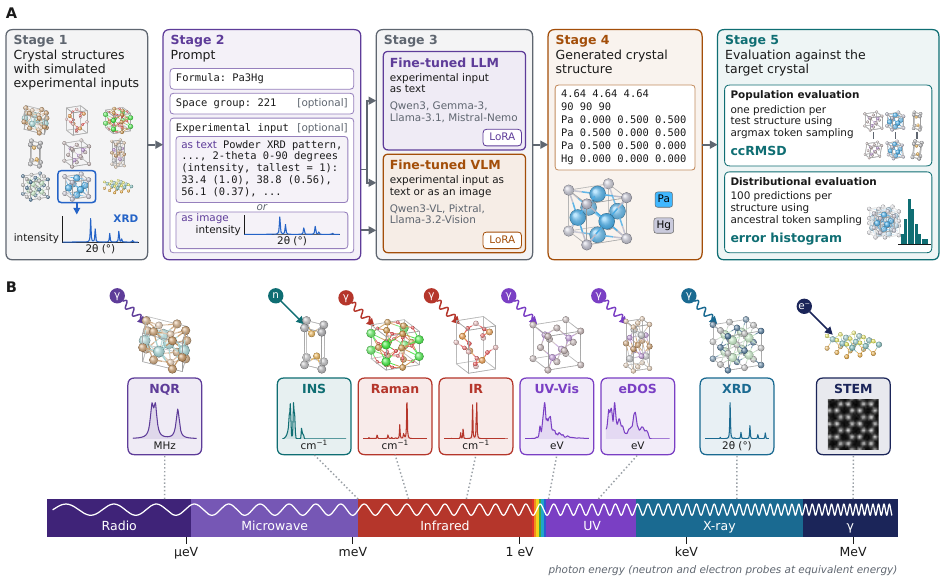}
\caption{\textbf{Overview of CharacterizationBench.} Panel \textbf{A} shows the procedure shared by all modalities for one illustrative material. Crystal structures are paired with simulated experimental inputs (stage 1). A prompt contains the stoichiometry and, optionally, the space group and the experimental input, which is given as text or as a rendered image (stage 2). A language model (LLM) or vision-language model (VLM) fine-tuned with low-rank adaptation (LoRA) (stage 3) generates the lattice parameters and atomic coordinates of a crystal (stage 4). The generated crystal is compared with the target crystal in population evaluations, which score one greedy prediction per test structure, and in distributional evaluations, which score 100 sampled predictions per structure (stage 5). Panel \textbf{B} shows the eight experimental modalities on a common axis of photon energy. Each box shows one example experimental input, the crystal above the box is the material of that example, and a dotted line joins the box to the axis. The positions are schematic. The symbols $\gamma$, n and e$^{-}$ mark photon, neutron and electron probes. INS and STEM use neutrons and electrons, and each is placed where a photon would have the approximate energy of that probe.}
\label{fig:overview}
\end{figure}

We benchmark how well large language models (LLMs) and vision language models (VLMs) perform CSP when a simulated experimental input is added to the prompt \cite{brown2020language,liu2023visual,li2025hybridllmgnn,choudhary2024atomgpt,choudhary_microscopygpt_2025}.
We call this benchmark \textbf{CharacterizationBench}. It extends the AtomBench CSP benchmarking framework of our research group \cite{campbell2026atombench} in two ways (Fig.~\ref{fig:overview}).
First, we add paired evaluations that measure the change in CSP performance from adding a single experimental modality as a conditioning variable, relative to conditioning on stoichiometry alone.
Second, we assemble a suite of eight benchmark datasets, each with a fixed split and the same prompt format, from existing datasets, six of them from the JARVIS-DFT database, that pair crystal structures with simulated characterization data \cite{choudhary2020jarvis,garrity2021wannier,choudhary2025jarvisinfra}.
The eight modalities are nuclear quadrupole resonance (NQR), infrared spectroscopy (IR), Raman spectroscopy, inelastic neutron scattering (INS), ultraviolet-visible absorption spectroscopy (UV-Vis), electronic density of states (eDOS), X-ray diffraction (XRD), and scanning transmission electron microscopy (STEM) \cite{smith1971nqr,biliskov2022infrared,jones2019raman,parker2011neutrons,wathudura2025uvvis,choudhary2020dfptir,choudhary2018optoelec,bunaciu2015xrd,pennycook2018stem}.

We investigate five questions (table~\ref{tab:experiments}). First, when a model is conditioned on stoichiometry and a single experimental modality, is CSP performance better with the experimental input given as text or as an image?
Previous studies have investigated CSP using both textual and graphical inputs \cite{choudhary2025diffractgpt,choudhary_microscopygpt_2025}.
These representations have been directly compared for unit-cell-volume calculation \cite{alampara_probing_2025} but, to our knowledge, not for full crystal structure reconstruction.
We compare the two representations for each experimental modality and hypothesize that textual inputs will give better CSP performance than visual inputs.
Featurization can improve learning efficiency \cite{guyon2003feature}, and we posit that encoding the experimental input as text helps in a similar way, because it reduces each input to a short list of features, such as peak positions and intensities, and removes the noise that the simulated STEM images carry (\methodsref).

Second, what is the relationship between the number of parameters of the pretrained models and CSP performance? Language models with more parameters reach a lower test loss \cite{kaplan2020scaling,hernandez2021transfer}. We hypothesize that, within a model family, models with more parameters achieve better CSP performance.

Third, does conditioning on space group improve CSP performance? The space group fixes the crystal system, and with it the constraints on the lattice parameters, and it restricts the atoms to the Wyckoff positions of that group, which are its sets of symmetry-equivalent sites.
Crystal generative models that build in or condition on the space group report gains in the quality of the generated structures \cite{jiao2024spacegroup,cao2025crystalformer,antunes_crystal_2024}.
We therefore hypothesize that adding the space group to the prompt will improve CSP performance for every modality.

Fourth, which of the eight experimental modalities provides the greatest improvement in CSP performance relative to conditioning on stoichiometry alone? We hypothesize that XRD and STEM provide the greatest improvement, because they measure the atomic arrangement directly.
Diffraction peaks encode the lattice spacings and the atomic positions \cite{rietveld1969profile,bunaciu2015xrd}, and atomic-resolution STEM images show the projected atomic columns \cite{pennycook2018stem}.
Language models have already been trained to generate crystal structures from each of these two experimental inputs \cite{choudhary2025diffractgpt,johansen_decifer_2026,choudhary_microscopygpt_2025}, and other generative models determine crystal structures from powder diffraction patterns \cite{riesel2024crystalyze,lai2025xtalnet,guo2025pxrdnet,li2025pxrdgen}.
The other six experimental inputs record vibrational, electronic or nuclear responses, which depend on the atomic arrangement only through the interatomic forces, the electronic structure or the local electric field gradients, and structure generation from Raman spectra has been reported to be less accurate than generation from XRD patterns \cite{abel_ramangpt_2026}.

Fifth, how does the distribution of sampled structures respond to the experimental input?
We expect the entropy of the distribution of reconstruction errors to be lower for a model that saw the experimental input than for the same model given the stoichiometry alone, because each experimental input carries fine-grained information about the crystal structure, to a degree that varies between the experimental inputs \cite{shannon1948mathematical}.

\begin{figure}[htbp]
\centering
\includegraphics[width=\linewidth]{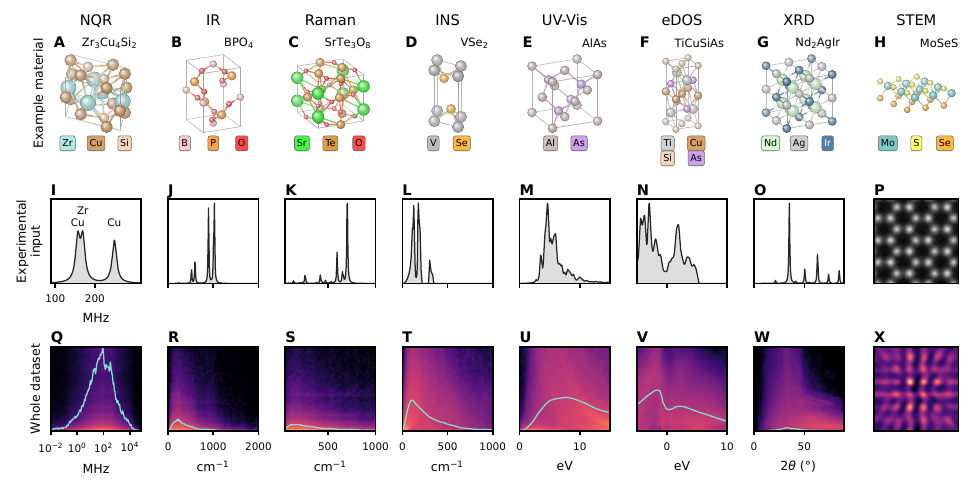}
\caption{\textbf{The eight datasets of CharacterizationBench.} {Each column shows one dataset. Panels \textbf{A} to \textbf{H} show the crystal structure of one example material from each dataset. Panels \textbf{I} to \textbf{P} show the experimental input of the example material above them, which is a set of NQR lines labelled with the element of the nucleus in panel \textbf{I}, a spectrum in panels \textbf{J} to \textbf{N}, a powder XRD pattern in panel \textbf{O} and a simulated STEM image in panel \textbf{P}. NQR lines and XRD peaks are drawn as Lorentzians with a width chosen for display. Panels \textbf{Q} to \textbf{W} are density maps of all experimental inputs of the NQR, IR, Raman, INS, UV-Vis, eDOS and XRD datasets, in which a brighter colour marks an intensity that more structures have at that position, and the line is the mean experimental input of the dataset. Panel \textbf{X} is the mean of all STEM images. Panels \textbf{J} to \textbf{O} share their horizontal axes with the panels below them.}}
\label{fig:data_overview}
\end{figure}

\sectionresults
\papersubsection{Datasets and benchmark design}
\textbf{CharacterizationBench} comprises eight datasets, one per modality, each of which pairs crystal structures with an experimental input that is computed rather than measured (Fig.~\ref{fig:data_overview} and table~\ref{tab:appendix_splits}).
The NQR dataset contains nuclear quadrupole resonance frequencies computed from density functional theory electric field gradients \cite{choudhary2020dfptir,choudhary2020efg}.
The IR dataset contains infrared absorption spectra obtained from density functional perturbation theory \cite{choudhary2020dfptir}, and the Raman dataset contains computed Raman spectra from the Computational Raman Database \cite{bagheri2023,abel_ramangpt_2026}.
The INS dataset contains phonon densities of states, which stand in for INS spectra and are not weighted by neutron scattering cross sections \cite{choudhary2020dfptir,choudhary2018elastic,alignn2026}.
The UV-Vis dataset contains the imaginary part of the frequency-dependent dielectric function, and the eDOS dataset contains electronic densities of states \cite{choudhary2020dfptir,choudhary2018optoelec}.
The XRD dataset contains simulated powder diffraction patterns \cite{choudhary2025diffractgpt}, and the STEM dataset contains simulated STEM images of two-dimensional materials \cite{choudhary2023atomvision,choudhary_microscopygpt_2025}.
The source publications compare each computed input, or a related computed quantity such as a band gap, with measurements on a subset of the materials, except for the INS dataset, for which we found no published comparison with experiment (\methodsref).
We treat each dataset as an approximation to experimental data whose agreement with experiment is known only for these subsets.

We use two types of experiments, which we call \textbf{population evaluations} and \textbf{distributional evaluations}.
In a population evaluation, a trained model produces one prediction per structure in the test set using greedy decoding, which takes the most probable token at every step, and statistical measures compare the populations of predicted and target structures.
In a distributional evaluation, a trained model produces many predictions for a single test structure by sampling, and the errors of these predictions are compiled into a histogram.

Every evaluation is specified by a triple $(m, D, c_{gx})$, where $m$ is the pretrained model, $D$ is the characterization dataset, and $c_{gx}$ is the prompt constructor.
All prompts contain the stoichiometry of the target crystal, and $g,x \in \{0,1\}$ are booleans indicating whether the prompt also contains the space group and the experimental input, respectively, which gives the set of prompt constructors $\mathcal{C}=\{c_{00},c_{10},c_{01},c_{11}\}$.
For each triple, the model is fine-tuned on the training split of $D$ with low-rank adaptation (LoRA).
The reconstruction error $\mathcal{E}(\mathbf{M},\hat{\mathbf{M}})$ of a prediction $\hat{\mathbf{M}}$ for a target crystal $\mathbf{M}$ is the average minimum distance (AMD) between the two crystals \cite{widdowson2022average}, and the continuous-corrected root mean squared displacement (ccRMSD) is the root mean square of $\mathcal{E}$ over the scored predictions of the test set.
We also report the other AtomBench metrics, which are the mean absolute error (MAE) and the Kullback-Leibler divergence (KLD) of the lattice parameters and the root mean squared displacement of the matched structures (\methodsref).

\papersubsection{Population evaluations}
We define a \textbf{size ladder} as a set of models of one family and generation that differ in their number of parameters. Experiment one is a population evaluation on two size ladders, $\mathcal{L}_{\text{Gemma}}$ and $\mathcal{L}_{\text{Qwen}}$. The former has four Gemma-3 models from 270 million to 12 billion parameters, and the latter has five Qwen3 models from 600 million to 14 billion parameters.
Letting $\mathcal D$ be the set of all eight characterization datasets, experiment one covers all triples in $(\mathcal{L}_{\text{Gemma}} \cup \mathcal{L}_{\text{Qwen}})\times \mathcal{D} \times \mathcal{C}$, giving 288 population evaluations.

Next, we define an \textbf{encoding pair} as two models of one family, one of which has a vision encoder. Experiment two is a population evaluation that tests whether a visual or a textual encoding of the experimental input is better for CSP using three encoding pairs from the Qwen, Llama and Mistral model families. Each model has roughly 8 to 12 billion parameters.
All six models are fine-tuned on every dataset with the four textual prompt constructors, and the three VLMs are also fine-tuned with the experimental input given as an image, with and without the space group. Experiment two therefore comprises 240 population evaluations, and experiments one and two together comprise 528 (table~\ref{tab:experiments} and \methodsref).

\begin{figure}[htbp]
\centering
\includegraphics[width=1\linewidth]{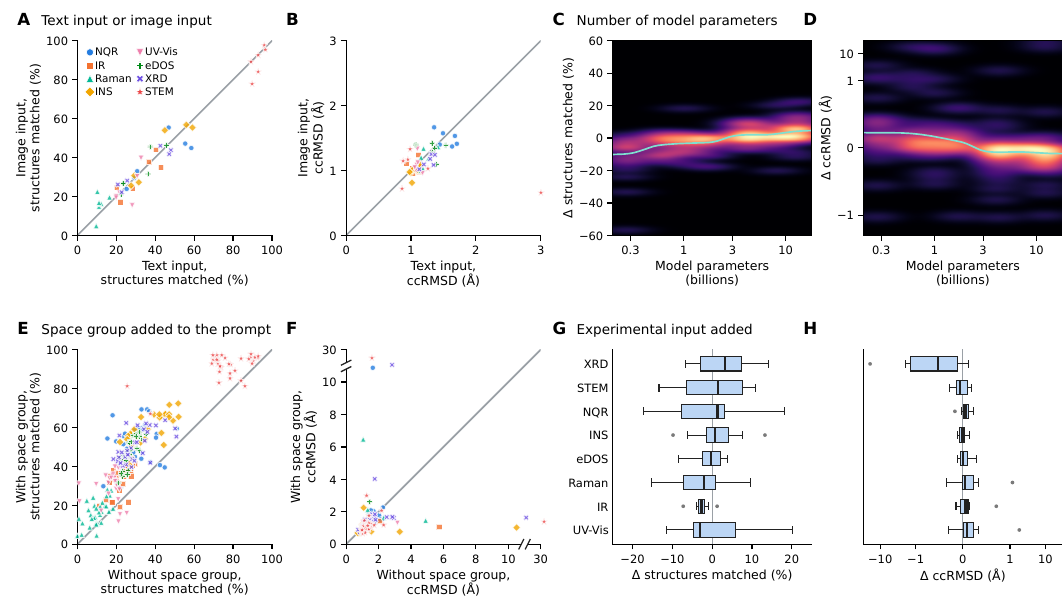}
\caption{\textbf{Population evaluations of the four questions investigated (experiments one and two).} For each question, the left panel gives the percentage of test structures matched and the right panel ccRMSD. In panels \textbf{A} and \textbf{B}, each point is one VLM on one dataset with the experimental input as text (horizontal axis) and as an image (vertical axis). Panels \textbf{C} and \textbf{D} plot, against the number of parameters, the change ($\Delta$) of every population evaluation of both size ladders relative to the median of its size ladder, dataset and prompt constructor. A brighter colour marks more population evaluations, and the pale line is their mean at each number of parameters. In panels \textbf{E} and \textbf{F}, each point is a pair of population evaluations without (horizontal axis) and with (vertical axis) the space group in the prompt. Panels \textbf{G} and \textbf{H} show, for each dataset, the change when the experimental input is added to the prompt, for the Qwen3 size ladder. Boxes span the interquartile range, black lines mark medians, and whiskers reach at most 1.5 times that range. The ccRMSD axes are logarithmic beyond 1~\AA{} (panels \textbf{D} and \textbf{H}) and drawn at a smaller scale beyond 10~\AA{} (panel \textbf{F}).}
\label{fig:hypotheses}
\end{figure}

We answer the first four questions with the population evaluations of experiments one and two (Fig.~\ref{fig:hypotheses}).
We measure CSP performance with two quantities. The first is the percentage of test structures that are matched, which means that \textit{pymatgen StructureMatcher} \cite{Ong2013pymatgen} maps the predicted crystal onto the target crystal within fixed tolerances, and the second is ccRMSD. Because ccRMSD is sensitive to single extreme predictions, we compare medians over the population evaluations of each comparison.
Table~\ref{tab:best} gives the population evaluation with the lowest ccRMSD for each dataset.
The percentage of structures matched differs more between the datasets than the experimental input changes it within a dataset (table~\ref{tab:appendix_hypotheses}), so Table~\ref{tab:best} compares datasets and not experimental techniques.
The supplementary materials give the numbers behind every statement of this section, including the number of pairs in which each metric improves, the medians, and the rank correlations with their $P$ values (\supptextref{sec:population}, tables~\ref{tab:appendix_hypotheses} and~\ref{tab:appendix_ccrmsd_per_model}, and fig.~\ref{fig:best_worst}).

For the first question, we compare each VLM on each dataset with the experimental input given as text and given as an image.
Neither encoding gives a consistently higher percentage of structures matched. Each gives the higher percentage in about half of the comparisons, and the two medians agree to within one percentage point. The image gives the lower ccRMSD in most comparisons (\supptextref{sec:population}).
Our hypothesis that textual inputs give better CSP performance is therefore not supported.
For a practitioner, a plot of the measurement or the STEM image itself can be given to a VLM directly, because reducing it to text first does not improve the predictions.

For the second question, we compute the Spearman rank correlation between each metric and the number of parameters within each size ladder.
Larger models perform better. In both size ladders ccRMSD decreases as the number of parameters increases, and this correlation is statistically significant. The percentage of structures matched increases, and this correlation is significant only for the Gemma-3 size ladder (\supptextref{sec:population}).
Our hypothesis is therefore supported by ccRMSD for both size ladders, and by the percentage of structures matched for the Gemma-3 size ladder only.
For a practitioner, a tenfold increase in the number of parameters adds fewer matched structures than the space group does.

For the third question, we compare pairs of population evaluations that differ only in whether the prompt contains the space group.
The space group is the most effective piece of information that we tested. It raises the percentage of structures matched in at least nine of ten pairs of every dataset, by a median of 17 percentage points over all pairs, whereas it lowers ccRMSD in fewer than six of ten pairs.
Our hypothesis is therefore supported for the percentage of structures matched, for every modality, and it is not supported for ccRMSD.
For a practitioner, a space group that is already known belongs in the prompt.
Because the space group in our prompts is that of the target crystal, this result is an upper bound on the benefit of symmetry information.

To address the fourth question, we compare pairs of population evaluations that differ only in whether the prompt contains the experimental input, as text or as an image (fig.~\ref{fig:hypotheses_supplement}).
Taken over all models and prompts, STEM and XRD provide the greatest improvement, with median gains of about 3 and 2 percentage points of structures matched, which is less than a fifth of the gain from the space group.
For each of the other six experimental inputs the median gain is smaller, and for three of them the median change is a loss.
The gain depends on the model. Within the Qwen3 size ladder XRD gives the largest gain (Fig.~\ref{fig:hypotheses}G and H), and within the Gemma-3 size ladder it does not (fig.~\ref{fig:hypotheses_supplement}C).
The gain also depends on the prompt. The STEM input raises the percentage of structures matched by a median of 13 percentage points when the space group is absent from the prompt, and it does not raise that percentage when the space group is present.
These results support our hypothesis when all models are taken together, but XRD does not provide the greatest improvement within the Gemma-3 size ladder.
For a practitioner, a diffraction pattern or an atomic-resolution image is the experimental input most worth giving to these models, and it matters most when the space group is unknown.

\begin{table}[htbp]
\centering
\caption{\textbf{The best population evaluation of each dataset.} For each dataset, the table gives the population evaluation with the lowest ccRMSD among the population evaluations of experiments one and two whose prompt contains the experimental input. The selection was made on the test set. Space group states whether the prompt contains the space group, Given as states whether the experimental input is given as text or as an image, and Experiment names the experiment. Train, Test and Val are the numbers of structures in the training, test and validation splits on which the model was fine-tuned and evaluated. ccRMSD is defined in the text, MAE-$a$ is the mean absolute error of the lattice constant $a$, Match Rate is the percentage of test structures matched by \textit{StructureMatcher}, and Mean RMSD is the root mean squared displacement of \textit{StructureMatcher} averaged over the matched structures, which is normalized by the cube root of the volume per atom and has no unit. Match Rate cannot be compared between columns that differ in Space group. For IR and for Raman, a second population evaluation has the same ccRMSD to two decimals. Tables~\ref{tab:appendix_exp1} and~\ref{tab:appendix_exp2} give every metric of every population evaluation.}
\label{tab:best}
{\small
\renewcommand{\arraystretch}{0.78}
\begin{tabular}{l>{\centering\arraybackslash}p{0.076\linewidth}>{\centering\arraybackslash}p{0.076\linewidth}>{\centering\arraybackslash}p{0.076\linewidth}>{\centering\arraybackslash}p{0.076\linewidth}>{\centering\arraybackslash}p{0.076\linewidth}>{\centering\arraybackslash}p{0.076\linewidth}>{\centering\arraybackslash}p{0.076\linewidth}>{\centering\arraybackslash}p{0.076\linewidth}}
 Input & NQR & IR & Raman & INS & UV-Vis & eDOS & XRD & STEM \\
\midrule
Best Model & {\fontsize{7}{6.6}\selectfont Qwen3-4B\par} & {\fontsize{7}{6.6}\selectfont Llama-3.2-11B-Vision\par} & {\fontsize{7}{6.6}\selectfont Qwen3-VL-8B\par} & {\fontsize{7}{6.6}\selectfont Gemma-3-12B\par} & {\fontsize{7}{6.6}\selectfont Qwen3-VL-8B\par} & {\fontsize{7}{6.6}\selectfont Gemma-3-12B\par} & {\fontsize{7}{6.6}\selectfont Gemma-3-12B\par} & {\fontsize{7}{6.6}\selectfont Qwen3-VL-8B\par} \\
Space group & yes & yes & yes & yes & no & yes & no & yes \\
Given as & text & text & image & text & image & text & text & image \\
Experiment & One & Two & Two & One & Two & One & One & Two \\
\midrule
Train & 8{,}769 & 2{,}805 & 2{,}805 & 11{,}395 & 2{,}805 & 12{,}800 & 12{,}800 & 2{,}805 \\
Test & 1{,}097 & 352 & 352 & 1{,}425 & 352 & 1{,}600 & 1{,}600 & 352 \\
Val & 1{,}096 & 350 & 350 & 1{,}424 & 350 & 1{,}600 & 1{,}600 & 350 \\
\midrule
ccRMSD (\AA) & 1.30 & 0.93 & 1.00 & 0.70 & 0.96 & 0.96 & 0.74 & 0.66 \\
MAE-$a$ (\AA) & 0.36 & 0.44 & 0.64 & 0.24 & 0.71 & 0.39 & 0.34 & 0.16 \\
Match Rate (\%) & 68.3 & 42.9 & 19.6 & 72.4 & 20.2 & 57.7 & 50.9 & 97.7 \\
Mean RMSD & 0.079 & 0.096 & 0.114 & 0.061 & 0.088 & 0.066 & 0.067 & 0.046 \\
\end{tabular}
}
\end{table}

\papersubsection{Distributional evaluation}
Experiment three is a distributional evaluation.
A population evaluation scores one greedy prediction per structure, so it cannot show how the distribution of structures that a model generates responds to the information in the prompt.
Experiment three measures this response for individual target crystals.

\begin{figure}[htbp]
\centering
\includegraphics[width=\linewidth]{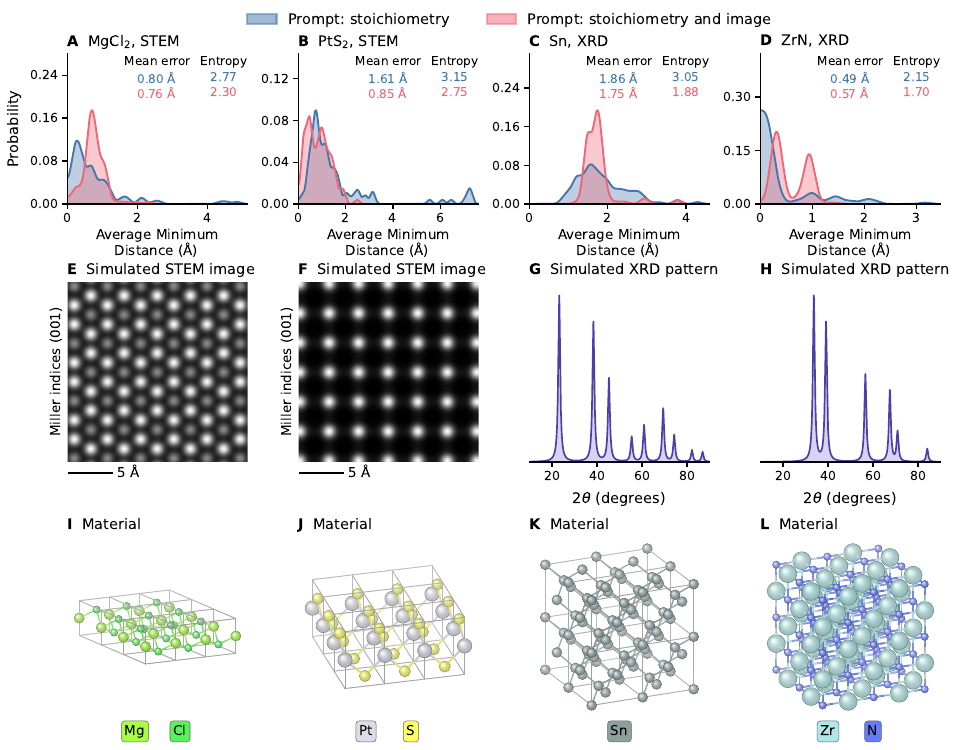}
\caption{\textbf{Error histograms of sampled predictions without and with the image.} Each column shows one test structure. The structures are layers of MgCl$_2$ and PtS$_2$ from the STEM dataset, and Sn and ZrN from the XRD dataset. Panels \textbf{A} to \textbf{D} show the error histograms of 100 sampled predictions of Qwen3-VL-8B for each structure. The blue histogram comes from the instance fine-tuned with the stoichiometry alone, and the red histogram from the instance fine-tuned with the stoichiometry and the image. The horizontal axis is the reconstruction error (the average minimum distance). Each histogram is drawn as a continuous curve (\methodsref). Each of these panels prints the mean error $\mathbb{E}[F(\mathcal{E})]$ and the Shannon entropy $H$ of both histograms. Panels \textbf{E} to \textbf{H} show the experimental inputs redrawn for display, as simulated STEM images without noise and as simulated XRD patterns with smooth peaks. The model receives images of 256 by 256 pixels. The Miller indices of the plane that a STEM image shows stand at the left side of the image, and the bar below the image gives the scale. Panels \textbf{I} to \textbf{L} show several unit cells of the true structures, outlined by thin lines.}
\label{fig:image_histograms}
\end{figure}

Experiment three uses Qwen3-VL-8B, the vision model of the Qwen encoding pair, with the LoRA weights obtained in experiment two.
We compare two fine-tuned instances of this model. The first instance was fine-tuned with the stoichiometry alone ($c_{00}$), and the second instance was fine-tuned with the stoichiometry and the experimental input as an image ($c^{\text{vis}}_{01}$).
We show two test structures of the STEM dataset, which are layers of MgCl$_2$ and PtS$_2$, and two test structures of the XRD dataset, which are Sn in the diamond cubic structure and ZrN in the rock salt structure (Fig.~\ref{fig:image_histograms}E to L).
For each instance and each of the four test structures, we sample 100 predicted crystals and collect their reconstruction errors into an \textbf{error histogram} $F(\mathcal{E})$.
We summarize each histogram with its mean $\mathbb{E}[F(\mathcal{E})]$, which we call the expected error or the mean error and which measures how far the sampled structures are from the target, and its Shannon entropy $H$, which measures how concentrated their errors are (\methodsref).

In all four cases the image lowers the entropy of the error histogram, and the expected error is only substantially reduced for PtS$_2$ (Fig.~\ref{fig:image_histograms}A to D).
For the other three structures the expected error changes by 0.12~\AA{} or less, and for ZrN it rises (\methodsref).
The lower entropy agrees with our expectation for the fifth question.
We perform a broader distributional evaluation using two textual models and find behavior conditional to the experimental modality and inclusion of the spacegroup (\supptextref{sec:distributional} and tables~\ref{tab:appendix_exp3} and~\ref{tab:exp3}).

\sectiondiscussion
\textbf{CharacterizationBench} fine-tunes language models for CSP on eight simulated characterization datasets and measures how the experimental input, the space group, the size of the model and the encoding of the experimental input each change CSP performance.

The results suggest four guidelines for practitioners.
First, the space group is worth more than any single experimental input. It raises the percentage of structures matched by a median of 17 percentage points, against about 3 for the best experimental input taken over all models and prompts.
Second, STEM and XRD, which probe the atomic arrangement directly, help most, but their benefit is small, varies between models, and comes mostly from prompts that lack the space group.
Third, a larger model performs better, but a tenfold increase in the number of parameters gains fewer matched structures than the space group does.
Fourth, a textual encoding of the experimental input is not better than a visual one, so the encoding can be chosen for convenience.

The distributional evaluation shows what an image changes for a single structure.
For all four structures of Fig.~\ref{fig:image_histograms} the image lowers the entropy of the error histogram, as we expected, but it lowers the mean error substantially only for PtS$_2$, and for ZrN the mean error rises.
A lower entropy of the error histogram is therefore not by itself evidence that the sampled structures are closer to the target.
In the distributional evaluation of the text models, adding the XRD pattern to a stoichiometry-only prompt lowers the mean error for Qwen3-4B and raises it for Gemma-3-4B, so its benefit depends on the model (\supptextref{sec:distributional}).

Our study has limitations.
All experimental inputs are simulated, and their agreement with experiment has been examined for small subsets of the materials at most (\methodsref).
Each evaluation uses a single training run.
We ran no method other than fine-tuned language models on our datasets. Generative models built for powder diffraction report match rates of 67\% and 82\% for simulated patterns of their own datasets \cite{riesel2024crystalyze,li2025pxrdgen}, against 51\% for our highest percentage of structures matched with only the stoichiometry and the XRD pattern in the prompt. The datasets differ, so these values are not directly comparable.
ccRMSD is sensitive to single extreme predictions, as in the six evaluations with a ccRMSD above 15~\AA{}, and it compares the geometry of two crystals without comparing their compositions, which is why we report it together with the percentage of structures matched and the lattice parameter errors.
We leave to future work CSP conditioned on several modalities at once, the reduction of the dimensionality of image inputs, and whether a model trained for CSP selects measurements that distinguish between plausible structures.
We will expand the benchmark datasets and the training pipeline to further characterization measurements, and integrate the resulting models into self-driving laboratories, where they can propose candidate structures directly from the measurements taken during synthesis.

\section*{Acknowledgments}
This work was supported by the National Science Foundation under Award
No.~2607469 and the U.S. Department of Energy under Award No.~DE-SC0026725.
During the preparation of this work, the authors used large language models
(LLMs) to assist with drafting and editing portions of this manuscript. After
using these tools, the authors reviewed and edited the content as needed and
take full responsibility for the content of the published article.
\paragraph*{Author contributions:}
K.C. conceived the idea. C.R.C., A.A. and K.C. performed the calculations. All authors contributed to the discussion and to the writing of the manuscript.
\paragraph*{Competing interests:}
The authors declare no competing interests.
\paragraph*{Data, code, and materials availability:}
The code and the tabulated results of this work are available at \url{https://github.com/atomgptlab/charbench/releases/tag/v12.30.2026}.
The datasets are available at \url{https://huggingface.co/datasets/knc6/characterizationbench}.
The benchmarks will be available on the AtomGPTLab JARVIS-Leaderboard \cite{choudhary2024jarvisleaderboard} at \url{https://github.com/atomgptlab/jarvis_leaderboard}, and applications built on the fine-tuned models will be available at \url{https://atomgpt.org/apps}.

\printbibliography

\clearpage
\setcounter{figure}{0}
\setcounter{table}{0}
\renewcommand{\thefigure}{S\arabic{figure}}
\renewcommand{\thetable}{S\arabic{table}}
\renewcommand{\theHfigure}{supplementary.\arabic{figure}}
\renewcommand{\theHtable}{supplementary.\arabic{table}}
\begin{center}
{\LARGE\bfseries Supplementary Information\par}
\end{center}
\renewcommand{\contentsname}{Table of Contents}
\addtocontents{toc}{\protect\setcounter{tocdepth}{2}}
\tableofcontents
\clearpage
\setcounter{secnumdepth}{2}
\setcounter{section}{0}
\renewcommand{\thesection}{\Alph{section}}

\suppgroup{Materials and Methods}

\suppsection{Datasets and prompts}{sec:datasets}
\suppsubsection{Sources and prompts}
Six of the eight datasets derive from the JARVIS-DFT database (Joint Automated Repository for Various Integrated Simulations) \cite{choudhary2020jarvis,choudhary2025jarvisinfra}, the Raman spectra come from the Computational Raman Database, which is built on structures of the Materials Project \cite{bagheri2023}, and the structures of the STEM dataset come from the Computational 2D Materials Database (C2DB) \cite{choudhary_microscopygpt_2025}. The eight datasets correspond to nuclear quadrupole resonance (NQR), infrared spectroscopy (IR), Raman spectroscopy, inelastic neutron scattering (INS), ultraviolet-visible absorption spectroscopy (UV-Vis), electronic density of states (eDOS), X-ray diffraction (XRD), and scanning transmission electron microscopy (STEM). The number of structures in each dataset and split is given in table~\ref{tab:appendix_splits}, for each experiment.
The datasets derive from the following calculations: electric field gradients for NQR \cite{choudhary2020efg}, density functional perturbation theory for IR \cite{choudhary2020dfptir}, the Computational Raman Database for Raman \cite{bagheri2023,abel_ramangpt_2026}, phonon densities of states for INS \cite{choudhary2018elastic,alignn2026}, frequency-dependent dielectric functions for UV-Vis and electronic densities of states for eDOS \cite{choudhary2018optoelec}, simulated powder diffraction patterns for XRD \cite{choudhary2025diffractgpt}, and simulated images of two-dimensional materials for STEM \cite{choudhary2023atomvision,choudhary_microscopygpt_2025}.

Prompts are constructed in the Alpaca format. The field \texttt{\#\#\# Instruction:} holds the same sentence in every prompt. The field \texttt{\#\#\# Input:} holds the composition, then, depending on the prompt constructor, the space group number and the experimental input, and last the request to generate the crystal structure.
The composition is given as the reduced chemical formula, so the prompt does not state the number of atoms in the unit cell. The space group number is found from the target crystal with JARVIS-Tools \cite{choudhary2020jarvis,choudhary2025jarvisinfra}, with a tolerance of 0.01~\AA{} on the atomic positions in the symmetry search (the parameter \texttt{symprec}).
For the IR, Raman, INS, UV-Vis, eDOS and XRD datasets the experimental input is written as the positions and relative intensities of up to 20 of the tallest peaks, listed in order of position.
Each spectrum is scaled to a maximum of 1 and its peaks are found with the SciPy \texttt{find\_peaks} function with a minimum height of 0.01 and a prominence threshold of 0.05.
The XRD patterns are simulated with JARVIS-Tools \cite{choudhary2020jarvis,choudhary2025jarvisinfra} for a wavelength of 1.54184~\AA{} (Cu K$\alpha$) between 0 and 90 degrees of $2\theta$, and every reflection is broadened to a Gaussian with a standard deviation of 0.1 degrees on a grid of 0.1 degrees.
For the NQR dataset the experimental input is a list of the resonance frequencies, each with the element of its nucleus, of which the 20 highest frequencies are kept when a structure has more, and for the STEM dataset it is a list of the positions and brightnesses of the atomic columns found in the image.
The simulated STEM images carry noise, so the atomic columns are the local maxima of the image after it is smoothed with a Gaussian with a standard deviation of 2 pixels. Maxima must lie at least 1~\AA{} apart and reach at least 20\% of the height of the highest maximum, and at most the 50 brightest are listed. Their positions are given in \AA{} from the top left corner of the image, for a pixel size of 0.05~\AA{}, which gives every image a field of view of 12.8 by 12.8~\AA{}. The pixel size is not stored with the images. We took it from the settings of the simulation and checked it by comparing the spacing of the atomic columns in each image with the spacing in the structure. The median ratio of the two spacings over 3{,}505 materials is 0.99.
For the visual prompt constructors $c^{\text{vis}}_{g1}$, the experimental input is supplied as an image: a line plot of the spectrum or diffraction pattern, a stick plot of the NQR lines, or the STEM image itself.
Every image has 256 by 256 pixels. A plot shows one black line or a set of black sticks, with numbered ticks and an axis label, and with the tallest point of a spectrum or diffraction pattern scaled to 1. The horizontal range of the plot is the same for all structures of a dataset, except for the NQR dataset, where it ends 10\% above the highest frequency of the structure. The STEM image carries no axes and no scale bar.
\texttt{\#\#\# Output:} is a text of the corresponding crystal, which holds the lattice lengths with two decimals, the lattice angles cut to whole degrees, and one line per atom with the element and the fractional coordinates with three decimals. Model-specific EOS tokens are appended to prompts.
A sample prompt from the XRD dataset is:
\begin{Verbatim}[breaklines=true,fontsize=\footnotesize]
### Instruction:
Below is a description of a material.
### Input:
The chemical formula is: Pa3Hg.
The space group number is: 221.
Powder XRD pattern, Cu K-alpha, up to 20 tallest peaks, 2-theta 0-90 degrees (intensity, tallest = 1): 33.4 (1.0), 38.8 (0.56), 56.1 (0.37), 66.9 (0.46), 70.3 (0.13), 83.3 (0.07).
Generate atomic structure description with lattice lengths, angles, coordinates and atom types.
### Output:
4.64 4.64 4.64
90 90 90
Pa 0.000 0.500 0.500
Pa 0.500 0.000 0.500
Pa 0.500 0.500 0.000
Hg 0.000 0.000 0.000
\end{Verbatim}

\suppsubsection{Agreement of the simulated experimental inputs with experiment}
This subsection states, for each dataset, what the experimental input is and how its source publication compares the computed quantity with experiment.
The NQR dataset contains nuclear quadrupole resonance frequencies computed from density functional theory electric field gradients, which have a mean absolute deviation of $1.17\times10^{21}$~V\,m$^{-2}$ from measured values \cite{choudhary2020dfptir,choudhary2020efg}.
The IR dataset contains infrared absorption spectra obtained from density functional perturbation theory calculations of the zone-centre phonons and Born effective charges, whose mode frequencies have a mean absolute deviation of 8.36~cm$^{-1}$ from the measured frequencies of eight materials \cite{choudhary2020dfptir}.
The Raman dataset contains Raman spectra computed for the same class of phonon modes, taken from the Computational Raman Database, whose peak positions differ from the measured peak positions of four minerals by an average of between 2.6 and 18.5~cm$^{-1}$ per mineral \cite{bagheri2023,abel_ramangpt_2026}.
The INS dataset contains phonon densities of states, which stand in for INS spectra and are not weighted by neutron scattering cross sections, and it is the one dataset for which we found no published comparison with experiment \cite{choudhary2020dfptir,choudhary2018elastic,alignn2026}.
The UV-Vis dataset contains the imaginary part of the frequency-dependent dielectric function, and its source publication reports a mean absolute error of 2.62 for the computed static dielectric constants of 28 materials against experiment \cite{choudhary2020dfptir,choudhary2018optoelec}.
The eDOS dataset contains electronic densities of states, and the same publication reports mean absolute errors of 1.33~eV for the band gap of the OptB88vdW density functional and 0.51~eV for the band gap of the TB-mBJ density functional, for 54 materials against experiment \cite{choudhary2020dfptir,choudhary2018optoelec}.
The XRD dataset contains simulated powder diffraction patterns. Its source publication overlays the simulated patterns of Si, LaB$_6$, SiC, MgB$_2$ and HfC on measured patterns, each scaled to a maximum of 1, and compares them by eye, without a numerical measure of agreement \cite{choudhary2025diffractgpt}. It describes the agreement as close for Si and as excellent up to 60 degrees of $2\theta$ for LaB$_6$ and HfC, and it notes that the relative peak heights differ, that the simulated pattern of SiC has additional peaks near 30 degrees, and that the two patterns of MgB$_2$ differ in a peak near 20 degrees and in the peaks above 60 degrees.
The STEM dataset contains simulated STEM images of two-dimensional materials. The publication of the simulation compares simulated images of graphene, FeTe and MoS$_2$ with experimental images by eye and gives no numerical measure of agreement \cite{choudhary2023atomvision}. A later publication applies a model that was fine-tuned on such simulated images to one experimental image of each of the same three materials and judges the generated structures by inspection, also without a numerical measure. It describes the structures generated for graphene and MoS$_2$ as reasonable, and it reports that the structure generated for FeTe deviates from the experimentally known structure \cite{choudhary_microscopygpt_2025}.
We treat each dataset as an approximation to experimental data. Its agreement with experiment has been examined only for the subsets of materials described above, and for the INS dataset it has not been examined.

\suppsubsection{Number of structures in each split}
Table~\ref{tab:appendix_splits} gives the number of structures in each dataset and split, for each experiment.
The entries of each dataset are sorted by identifier, shuffled with a fixed seed, and divided into 80\% for training, 10\% for validation and the rest for testing. Experiment one uses the first 16{,}000 entries of the shuffled XRD dataset and of the shuffled eDOS dataset, and experiment two uses the first 3{,}507 entries of every shuffled dataset. The split does not group the entries by composition or by structure, so a test structure can have the same reduced formula as a training structure. The STEM dataset is the same in experiments one and two. For the other seven datasets, the entries of experiment two all lie in the training set of experiment one, so the test sets of the two experiments share no entry.

\begin{table}[htbp]
\centering
\caption{\textbf{Number of structures in each dataset and split, for each experiment.} Experiment one uses every dataset in full, except that it uses 16{,}000 structures of the XRD dataset and 16{,}000 structures of the eDOS dataset. Experiment two uses 3{,}507 structures of each dataset, which is the size of the STEM dataset. The distributional evaluations fine-tune no model. Experiment three samples predictions of Qwen3-VL-8B, which was fine-tuned in experiment two, for two test structures of the XRD dataset and two of the STEM dataset. The distributional evaluation of the text models (\supptextref{sec:distributional}) samples predictions of Qwen3-4B and Gemma-3-4B, which were fine-tuned in experiment one, for ten test structures of each dataset except STEM. A hyphen marks a dataset that is not part of an evaluation.}
\label{tab:appendix_splits}
{\small
\begin{tabular}{lrrrrrrrr}
 & NQR & IR & Raman & INS & UV-Vis & eDOS & XRD & STEM \\
\midrule
\multicolumn{9}{l}{Experiment one} \\
\hspace{1em}Total & 10{,}962 & 4{,}805 & 5{,}074 & 14{,}244 & 7{,}056 & 16{,}000 & 16{,}000 & 3{,}507 \\
\hspace{1em}Train & 8{,}769 & 3{,}844 & 4{,}059 & 11{,}395 & 5{,}644 & 12{,}800 & 12{,}800 & 2{,}805 \\
\hspace{1em}Val & 1{,}096 & 480 & 507 & 1{,}424 & 705 & 1{,}600 & 1{,}600 & 350 \\
\hspace{1em}Test & 1{,}097 & 481 & 508 & 1{,}425 & 707 & 1{,}600 & 1{,}600 & 352 \\
\midrule
\multicolumn{9}{l}{Experiment two} \\
\hspace{1em}Total & 3{,}507 & 3{,}507 & 3{,}507 & 3{,}507 & 3{,}507 & 3{,}507 & 3{,}507 & 3{,}507 \\
\hspace{1em}Train & 2{,}805 & 2{,}805 & 2{,}805 & 2{,}805 & 2{,}805 & 2{,}805 & 2{,}805 & 2{,}805 \\
\hspace{1em}Val & 350 & 350 & 350 & 350 & 350 & 350 & 350 & 350 \\
\hspace{1em}Test & 352 & 352 & 352 & 352 & 352 & 352 & 352 & 352 \\
\midrule
\multicolumn{9}{l}{Experiment three, Qwen3-VL-8B fine-tuned in experiment two} \\
\hspace{1em}Train & n/a & n/a & n/a & n/a & n/a & n/a & 2{,}805 & 2{,}805 \\
\hspace{1em}Test structures sampled & n/a & n/a & n/a & n/a & n/a & n/a & 2 & 2 \\
\midrule
\multicolumn{9}{l}{Distributional evaluation of the text models, Qwen3-4B and Gemma-3-4B fine-tuned in experiment one} \\
\hspace{1em}Train & 8{,}769 & 3{,}844 & 4{,}059 & 11{,}395 & 5{,}644 & 12{,}800 & 12{,}800 & n/a \\
\hspace{1em}Test structures sampled & 10 & 10 & 10 & 10 & 10 & 10 & 10 & n/a \\
\bottomrule
\end{tabular}
}
\end{table}

\suppsection{Models, fine-tuning and generation}{sec:models}
\suppsubsection{Models and fine-tuning}
All models are loaded through the Unsloth library with 4-bit quantization. Pretrained large language models (LLMs) used are Qwen3-0.6B, Qwen3-1.7B, Qwen3-4B, Qwen3-8B, Qwen3-14B, Gemma-3-270M, Gemma-3-1B, Gemma-3-4B, Gemma-3-12B, Llama-3.1-8B-Instruct, and Mistral-Nemo-Instruct-2407. Pretrained vision language models (VLMs) are Qwen3-VL-8B-Instruct, Llama-3.2-11B-Vision-Instruct, and Pixtral-12B-2409. We write Qwen3-VL-8B for Qwen3-VL-8B-Instruct and Llama-3.2-11B-Vision for Llama-3.2-11B-Vision-Instruct.

We fine-tune with low rank adaptation (LoRA), and we set rank $r=16$, scaling factor $\alpha=16$, bias $\mathbf b=0$, and dropout probability $p=0$. 
We apply LoRA adapters to all projections in the attention and multilayer perceptron blocks. 
For VLMs, LoRA adapters are applied only to the language model, with the vision encoder left frozen.
AdamW 8-bit is the optimizer with a learning rate between $7.07\times 10^{-5}$ and $2\times 10^{-4}$ depending on the model, linear decay, and a number of warmup steps equal to 10\% of the steps in one epoch (50 warmup steps for the 41 runs that were started first, which are 28 of the 32 runs of Qwen3-0.6B and 13 of the 32 runs of Qwen3-1.7B).
The weight decay is 0.01, except in the runs with the experimental input as an image, where it is 0.
Each model is trained for at most 50 epochs with early stopping, an effective batch size between 1 and 8 depending on the model, and a maximum sequence length of 2048 tokens, except in the runs with the experimental input as an image, which have no limit. The early stopping metric is the ccRMSD of structures generated for 50 validation records, rather than the validation loss. Early stopping checks are made every half epoch, with a patience of 4 checks.
A check counts only if at least 50\% of the generated structures can be read as a crystal, and the model of the check with the lowest ccRMSD generates the predictions for the test set.
Of the 41 runs that were started first, 32 used 200 validation records, a check every quarter of an epoch and a patience of 8 checks, and the other 9 began with these settings and continued with the settings above after an interruption. The 41 runs also used 4 gradient accumulation steps and a limit of 1{,}024 generated tokens (table~\ref{tab:appendix_hyperparameters}).
In experiment two, the runs with the experimental input as text and the runs with it as an image therefore differ in the weight decay and in the limit on the sequence length, in addition to the encoding.
Each model instance is trained with a single NVIDIA Grace-Blackwell GB10 GPU. Models are fine-tuned using AtomGPT, the primary software stack of which is Unsloth, Transformers, PEFT, and TRL.
The 528 population evaluations took 2{,}674 GPU hours of fine-tuning and test-set generation in total, 1{,}607 hours for the 288 population evaluations of experiment one and 1{,}067 hours for the 240 population evaluations of experiment two, including the time of jobs that were interrupted and resumed from a checkpoint.
Greedy decoding is used for the population evaluations. For the distributional evaluations, outputs are sampled at a temperature of 1 without top-$k$ or top-$p$ truncation.

\suppsubsection{Hyperparameters}
Table~\ref{tab:appendix_hyperparameters} gives the hyperparameters of fine-tuning, generation and sampling.

\begin{table}[htbp]
\centering
\caption{\textbf{Hyperparameters of fine-tuning and generation.} The upper part gives the settings that the 528 population evaluations of experiments one and two share, and the sampling settings of the two distributional evaluations, which use models that were fine-tuned in experiments one and two. The lower part gives the settings that depend on the model. Batch is the number of structures per forward pass, Accum. is the number of gradient accumulation steps, and Gen. batch is the number of test structures generated together. The effective batch size is the product of Batch and Accum. $^{a}$ marks the 41 population evaluations of Qwen3-0.6B and Qwen3-1.7B that were started first and the values that they use. $^{b}$ marks the values that 32 of these 41 used throughout. The other 9 started with these values and continued with the shared values after an interruption. The values of each population evaluation are recorded in the file \texttt{run/outputs/config.json} of its run directory in \texttt{results/}.}
\label{tab:appendix_hyperparameters}
{\small
\begin{tabular}{@{}l@{\hspace{1em}}p{0.55\textwidth}@{}}
\toprule
Hyperparameter & Value \\
\midrule
\multicolumn{2}{@{}l}{\textbf{Fine-tuning}} \\
\hspace{1em}Quantization of the pretrained model & \raggedright 4-bit (bitsandbytes) \tabularnewline
\hspace{1em}LoRA & \raggedright rank $r=16$, $\alpha=16$, dropout 0, no bias \tabularnewline
\hspace{1em}LoRA target modules & \raggedright \texttt{q\_proj}, \texttt{k\_proj}, \texttt{v\_proj}, \texttt{o\_proj}, \texttt{gate\_proj}, \texttt{up\_proj}, \texttt{down\_proj} of the language model \tabularnewline
\hspace{1em}Optimizer & \raggedright 8-bit AdamW, $\beta_1=0.9$, $\beta_2=0.999$, $\epsilon=10^{-8}$ \tabularnewline
\hspace{1em}Weight decay & \raggedright 0.01 (0 when the experimental input is an image) \tabularnewline
\hspace{1em}Largest gradient norm & \raggedright 1 \tabularnewline
\hspace{1em}Learning-rate schedule & \raggedright linear warmup, then linear decay to 0 at the last of the 50 epochs \tabularnewline
\hspace{1em}Warmup & \raggedright 10\% of the steps of one epoch (50 steps$^{a}$) \tabularnewline
\hspace{1em}Largest number of epochs & \raggedright 50 \tabularnewline
\hspace{1em}Largest sequence length & \raggedright 2{,}048 tokens (no limit if the experimental input is an image) \tabularnewline
\hspace{1em}Numerical precision & \raggedright bfloat16 \tabularnewline
\hspace{1em}Seed & \raggedright 676767 (LoRA initialization: 3407) \tabularnewline
\hspace{1em}Size of the rendered images & \raggedright $256 \times 256$ pixels \tabularnewline
\midrule
\multicolumn{2}{@{}l}{\textbf{Early stopping}} \\
\hspace{1em}Metric & \raggedright ccRMSD of structures generated for 50 (200$^{b}$) validation structures \tabularnewline
\hspace{1em}Interval between checks & \raggedright half an epoch (a quarter of an epoch$^{b}$) \tabularnewline
\hspace{1em}Patience & \raggedright 4 (8$^{b}$) checks without a lower ccRMSD \tabularnewline
\hspace{1em}Condition for a check to count & \raggedright at least 50\% of the generated structures can be parsed \tabularnewline
\hspace{1em}Model kept for the test set & \raggedright the model of the check with the lowest ccRMSD \tabularnewline
\midrule
\multicolumn{2}{@{}l}{\textbf{Generation for the test set (experiments one and two)}} \\
\hspace{1em}Decoding & \raggedright greedy, one output per test structure \tabularnewline
\hspace{1em}Largest number of new tokens & \raggedright longest target text of the dataset plus 25 tokens (1{,}024 tokens$^{a}$) \tabularnewline
\midrule
\multicolumn{2}{@{}l}{\textbf{Sampling (distributional evaluations)}} \\
\hspace{1em}Decoding & \raggedright temperature 1, no top-$k$ or top-$p$ truncation \tabularnewline
\hspace{1em}Outputs, Qwen3-VL-8B & \raggedright until 100 can be parsed, at most 200 per structure \tabularnewline
\hspace{1em}Outputs, Qwen3-4B and Gemma-3-4B & \raggedright until 30 can be parsed, at most 60 per structure \tabularnewline
\bottomrule
\end{tabular}

\vspace{1.2em}

\begin{tabular}{llrrrrr}
\toprule
Experiment & Model & Runs & Batch & Accum. & Learning rate & Gen. batch \\
\midrule
One & Qwen3-0.6B$^{a}$ & 28 & 2 & 4 & $2 \times 10^{-4}$ & 8 \\
One & Qwen3-0.6B & 4 & 4 & 1 & $1.41 \times 10^{-4}$ & 32 \\
One & Qwen3-1.7B$^{a}$ & 13 & 2 & 4 & $2 \times 10^{-4}$ & 8 \\
One & Qwen3-1.7B & 19 & 4 & 1 & $1.41 \times 10^{-4}$ & 32 \\
One & Qwen3-4B & 32 & 4 & 1 & $1.41 \times 10^{-4}$ & 32 \\
One & Qwen3-8B & 32 & 4 & 1 & $1.41 \times 10^{-4}$ & 32 \\
One & Qwen3-14B & 32 & 4 & 1 & $1.41 \times 10^{-4}$ & 32 \\
One & Gemma-3-270M & 32 & 4 & 1 & $1.41 \times 10^{-4}$ & 128 \\
One & Gemma-3-1B & 32 & 8 & 1 & $2 \times 10^{-4}$ & 128 \\
One & Gemma-3-4B & 32 & 1 & 1 & $7.07 \times 10^{-5}$ & 64 \\
One & Gemma-3-12B & 32 & 1 & 1 & $7.07 \times 10^{-5}$ & 32 \\
Two & All six models & 240 & 2 & 1 & $1 \times 10^{-4}$ & 8 \\
\bottomrule
\end{tabular}}
\end{table}

\suppsection{Evaluation and experimental design}{sec:evaluation}
We use two types of experiments which we call \textbf{population evaluations} and \textbf{distributional evaluations}. 
The former has a trained model produce one prediction per structure in the test set using greedy decoding. 
Statistical measures are subsequently computed that compare the populations of predicted and target structures. 
The latter has a trained model produce many predictions for a single structure in the test set using ancestral sampling. 
The error of each prediction with respect to the target crystal is computed, and the errors are compiled into a histogram. 
We then compare the mean and the Shannon entropy of the error histograms between prompts while holding the target crystal and the pretrained model constant.
Table~\ref{tab:experiments} lists the five questions of this study and the three experiments that answer them.

\begin{table}[htbp]
\centering
\caption{{\textbf{This table contains guiding questions and the experiments used to investigate the questions.} The first four questions are answered with the population evaluations of experiments one and two, and the last question is answered with the distributional evaluation of experiment three.}}
\label{tab:experiments}
{\fontsize{9}{10}\selectfont
\begin{minipage}[t]{0.45\linewidth}
\textbf{A}\\[2pt]
\begin{tabular}[t]{@{}r@{\hspace{4pt}}p{0.90\linewidth}@{}}
\multicolumn{2}{@{}l}{Questions} \\
\midrule
1. & Is the experimental input better given as text or as an image? \\
\addlinespace[1.5pt]
2. & How does CSP performance depend on the number of model parameters? \\
\addlinespace[1.5pt]
3. & Does the space group in the prompt improve CSP performance? \\
\addlinespace[1.5pt]
4. & Which experimental input gives the greatest improvement? \\
\addlinespace[1.5pt]
5. & How does the distribution of sampled structures respond to the experimental input? \\
\end{tabular}
\end{minipage}\hfill
\begin{minipage}[t]{0.52\linewidth}
\textbf{B}\\[2pt]
\begin{tabular}[t]{@{}r@{\hspace{4pt}}p{0.90\linewidth}@{}}
\multicolumn{2}{@{}l}{Experiments} \\
\midrule
1. & Experiment one fine-tunes the nine models of the Qwen3 and Gemma-3 size ladders on each of the eight datasets with each of the four textual prompt constructors. \\
\addlinespace[1.5pt]
2. & Experiment two fine-tunes three encoding pairs, each an LLM and a VLM, on 2{,}805 of 3{,}507 structures of each dataset, with the experimental input given as text or as an image. \\
\addlinespace[1.5pt]
3. & Experiment three samples 100 predictions of Qwen3-VL-8B for single test structures of the XRD and STEM datasets, without and with the image of the experimental input. \\
\end{tabular}
\end{minipage}}
\end{table}

Both of these evaluations share a common setup. Let the inputs of an evaluation be the triple $(m, D, c_{gx})$, where $m$ is the pretrained language model, $D$ is the characterization dataset, and $c_{gx}$ is the prompt constructor. 
To have a diverse benchmark, we vary all of these parameters between different evaluations in this study. 
All prompts contain the stoichiometry of the target crystal, but they may or may not contain the target crystal's space group or experimental input as defined in $D$.  
Letting $g,x \in \{0,1\}$ with $g$ and $x$ being booleans specifying whether it is true that the prompt contains the space group or experimental input respectively, we define $\mathcal{C}=\{c_{00},c_{10},c_{01},c_{11}\}$ to be the set of all prompt constructors obtained by permuting $g$ and $x$. The prompts contain information only about the target crystal, so we define particular prompts to be $c_{gx}(\mathbf{M})$, where $\mathbf{M}$ is the target crystal.

All experiments use supervised fine-tuning (SFT) with low-rank adaptation (LoRA) to train the models to perform CSP.
Fine-tuning $m$ on the training split of $D$ using a particular $c_{gx}$ gives a set of LoRA weights $\theta^*_{m,D,c_{gx}}$:
\begin{gather}
    \theta^*_{m,D,c_{gx}} = \underset{\theta}{\text{SFT}}(m,D,c_{gx})
\end{gather}
Each unique $(m,D,c_{gx})$ triple has a corresponding $\theta^*_{m,D,c_{gx}}$. 

A central motif in our population and distributional evaluations is the use of the average minimum distance (AMD) continuous crystal distance function, denoted $d_{\text{AMD}}$.
This function has many conceptual strengths, as outlined by Widdowson et al \cite{widdowson2022average}.
In summary, it is invariant to crystal isometries, it is Lipschitz continuous under perturbations, and it is computationally cheap.
Each crystal is represented by an AMD vector $\mathbf{r}_{\text{AMD}}=(\bar{d}_{1},\dots,\bar{d}_{K})$, where $\bar{d}_{k}=\frac{1}{A}\sum_{a=1}^{A} d_{ak}$ is the distance from atom $a$ to its $k$-th nearest neighbor in the infinite periodic crystal, $d_{ak}$, averaged over the $A$ atoms of the unit cell.
The distance between two crystals $S$ and $Q$ is then $d_{\text{AMD}}(S,Q)=\lVert\mathbf{r}_{\text{AMD}}(S)-\mathbf{r}_{\text{AMD}}(Q)\rVert_{\infty}$, with $||\cdot||_{\infty}$ being the Chebyshev norm. We define the reconstruction error of a prediction $\hat{\mathbf{M}}$ to be $\mathcal{E}(\mathbf{M},\hat{\mathbf{M}})=d_{\text{AMD}}(\mathbf{M},\hat{\mathbf{M}})$ with $K=100$ ($K$ represents the length of each AMD vector).

For population evaluations we use the AtomBench CSP benchmarking framework and the associated measurements, such as mean absolute error (MAE) of lattice parameters $\{a,b,c,\alpha,\beta,\gamma\}$, Kullback-Leibler divergence (KLD) of the lattice parameters, root mean squared displacement given by \textit{pymatgen StructureMatcher} \cite{Ong2013pymatgen}, and continuous-corrected root mean squared displacement (ccRMSD):
\begin{gather}
    \text{ccRMSD}(\mathcal{D}_{\text{test}})=\sqrt{\frac{1}{N}\sum_{i=1}^N\mathcal{E}(\mathbf{M}_i,\hat{\mathbf{M}}_i)^2} \in \mathbb{R}^+.
\end{gather}
In the above equation $\mathcal{D}_{\text{test}}$ is the test set, and $N$ is the number of test structures whose prediction is scored.
ccRMSD is therefore a root mean square of distances between AMD vectors, and not of displacements of atoms.

Following AtomBench \cite{campbell2026atombench}, we evaluate each population evaluation with ccRMSD, the root mean squared displacement and the number of structures matched by \textit{StructureMatcher}, the MAE of each of the six lattice parameters, and the KLD between the predicted and target values of each lattice parameter.
\textit{StructureMatcher} is called with a fractional length tolerance of 0.3, a site tolerance of 0.5 and an angle tolerance of 10 degrees, and with its default settings otherwise, after both structures are reduced to their primitive Niggli cells. The lattice parameters of the MAE and of the KLD are those of these reduced cells. Two structures are matched when \textit{StructureMatcher} finds a mapping between them within these tolerances. The root mean squared displacement that it returns is divided by the cube root of the volume per atom, so it has no unit.
For the KLD of a lattice parameter, the target values and the predicted values of the scored structures are taken in the same order, each list is divided by its sum, and the Kullback-Leibler divergence $D_{\text{KL}}(p\,\Vert\,q)$ is computed with the target list as $p$ and the predicted list as $q$. The KLD therefore compares the two lists structure by structure, and no histogram is formed.

A prediction is scored when a text was generated for the test structure, the text can be read as a crystal, and the cell of that crystal has a volume of at least 1~\AA$^3$. ccRMSD, the MAE, the KLD and the root mean squared displacement are computed over the scored predictions. The percentage of structures matched is computed over all test structures, so a prediction that is not scored counts as not matched.
In experiment one, 274{,}210 of the 279{,}720 predictions are scored. Of the 5{,}510 that are not scored, 3{,}902 were never generated, because the generation of whole batches of test structures stopped with a runtime error of the software (\texttt{RuntimeError: p.attn\_bias\_ptr is not correctly aligned}) in 20 population evaluations of the Gemma-3 size ladder (1{,}599 for Gemma-3-270M, 1{,}855 for Gemma-3-1B, 192 for Gemma-3-4B and 256 for Gemma-3-12B). A further 1{,}282 are generated texts that could not be read as a crystal when they were generated, and 326 were not scored by AtomBench, 196 because AtomBench could not read them as a crystal and 130 because their cell has a volume below 1~\AA$^3$. In experiment two, 84{,}104 of the 84{,}480 predictions are scored, 255 are generated texts that could not be read as a crystal when they were generated, 121 were not scored by AtomBench (46 that it could not read as a crystal and 75 with a cell volume below 1~\AA$^3$), and none is missing because of the runtime error. Tables~\ref{tab:appendix_exp1} and~\ref{tab:appendix_exp2} give the number of scored predictions of every population evaluation.

In this study we perform two population evaluation experiments. 
For experiment one, let a \textbf{size ladder} $\mathcal{L}$ denote a set of models of one family and generation (Gemma-3 or Qwen3) that differ in their number of parameters. 
Experiment one uses a size ladder from the Gemma class of language models, denoted $\mathcal{L}_{\text{Gemma}}$, that contains 4 models ranging from 270 million parameters to 12 billion parameters.
Experiment one also uses a second size ladder from the Qwen class of language models, denoted $\mathcal{L}_{\text{Qwen}}$, that contains 5 models ranging from 600 million parameters to 14 billion parameters.
Letting $\mathcal D$ be the set of all eight characterization datasets, for experiment one we perform population evaluations on all triples $(m,D,c_{gx})$ obtained from $(\mathcal{L}_{\text{Gemma}} \cup \mathcal{L}_{\text{Qwen}})\times \mathcal{D} \times \mathcal{C}$ where $\times$ denotes the Cartesian product of sets.

Experiment two is designed to investigate in particular whether visual or textual encoding of the experimental input is superior for CSP by language models. 
Accordingly, we do not use size ladders. 
Let an \textbf{encoding pair} $\mathcal{P} = \{m_{\text{text}}, m_{\text{vis}}\}$ denote two models of one family, of which $m_{\text{vis}}$ has a vision encoder and $m_{\text{text}}$ has none. 
From the Qwen, Llama, and Mistral model families we use three encoding pairs $\mathcal{P}_{\text{Qwen}}$, $\mathcal{P}_{\text{Llama}}$, and $\mathcal{P}_{\text{Mistral}}$. The models belonging to the three encoding pairs have between roughly 8 and 12 billion parameters each. The two models of a pair carry different version names (section ``Models and fine-tuning''), and their numbers of parameters differ within this range, so the vision encoder is not the only difference between them.
To hold the amount of training data fixed across modalities, experiment two uses 3{,}507 structures from each dataset, the size of the STEM dataset. 

Let $\mathcal{M}_{\text{vis}}$ be the set of vision models belonging to the three encoding pairs
$\mathcal{P}_{\text{Qwen}}$, $\mathcal{P}_{\text{Llama}}$, and
$\mathcal{P}_{\text{Mistral}}$.
Because existing prompt constructors in $\mathcal{C}$ encode the experimental input only as text, we define $\mathcal{C}^{\text{vis}}=\{c^{\text{vis}}_{01},c^{\text{vis}}_{11}\}$ to be
prompt constructors that supply the experimental input as an image rather than as text. Both $c^{\text{vis}}_{01}$ and $c^{\text{vis}}_{11}$ give the stoichiometry of the target crystal in text, and $c^{\text{vis}}_{11}$ gives the space group in text. For experiment two we perform population evaluations on all triples obtained from
\begin{gather}
  \big((\mathcal{P}_{\text{Qwen}}\cup\mathcal{P}_{\text{Llama}}\cup\mathcal{P}_{\text{Mistral}})\times\mathcal{D}\times\mathcal{C}\big)
  \;\cup\;
  \big(\mathcal{M}_{\text{vis}}\times\mathcal{D}\times\mathcal{C}^{\text{vis}}\big).
\end{gather}
To measure directly whether visual or textual encoding is superior for CSP performance, we compare pairs of triples, $(m_{\text{vis}},D,c_{g1})$ and $(m_{\text{vis}},D,c^{\text{vis}}_{g1})$, where $m_{\text{vis}}\in \mathcal{M}_{\text{vis}}$, $D\in \mathcal{D}$, and $x=1$ are held fixed, and $c^{\text{}}_{g1} \in \mathcal{C}$ or $c^{\text{vis}}_{g1} \in \mathcal{C}^\text{vis}$ determine whether the VLM sees the experimental input as text or as an image.
The LLM of each encoding pair is not part of this comparison. Its population evaluations enter the comparisons for the third and the fourth question, together with those of the VLMs and of experiment one.

Experiment three uses the vision model Qwen3-VL-8B with the LoRA weights $\theta^*_{m,D,c}$ obtained in experiment two for two prompt constructors, $c_{00}$ (the stoichiometry alone) and $c^{\text{vis}}_{01}$ (the stoichiometry and the experimental input as an image), and the datasets STEM and XRD.
For a model $m$, a dataset $D$, a prompt constructor $c_{gx}$ and a target crystal $\mathbf M$ from the test set of $D$, we treat the prediction $\hat{\mathbf{M}}$ as a random variable whose distribution is induced by sampling from the model given the prompt $c_{gx}(\mathbf{M})$.
We sample until $R=100$ outputs parse as crystals, with at most 200 outputs per structure, compute $\mathcal{E}(\mathbf{M},\hat{\mathbf{M}})$ for each of them, and collect the 100 errors into an \textbf{error histogram} $F(\mathcal{E})$.
We summarize each error histogram with two numbers: its mean $\mathbb{E}[F(\mathcal{E})]$, which we call the expected error or the mean error, and its Shannon entropy $H=-\sum_{i=1}^I \frac{n_i}{R} \ln{\frac{n_i}{R}}$, where $n_i$ is the number of errors in the $i$-th of $I$ bins, each 0.1~\AA{} wide. The entropy uses the natural logarithm, so it is in nats.
The mean measures how far the sampled structures are from the target, and the entropy measures how concentrated their errors are.

The four test structures of Fig.~\ref{fig:image_histograms}, layers of MgCl$_2$ and PtS$_2$ from the STEM dataset and Sn and ZrN from the XRD dataset, were chosen by hand.
In Fig.~\ref{fig:image_histograms}, each error histogram is drawn as a continuous curve. Every sampled structure contributes a Gaussian with a standard deviation of 0.1~\AA{} centred at its error, and the part of a Gaussian that falls below zero is folded back to positive errors, because an error cannot be negative. The curve is scaled so that its height is the probability that an error falls into a bin of 0.1~\AA{} at that position. The mean and the entropy are computed from the errors and from the histogram with bins of 0.1~\AA{}, and not from the curve.
The distributional evaluation with Qwen3-VL-8B therefore comprises eight error histograms of 100 sampled predictions each, all of which Fig.~\ref{fig:image_histograms} shows. The limit of 200 outputs was never reached. In seven of the eight cases the first 100 outputs could all be read as crystals, and in one case 101 outputs were needed.
The mean errors without and with the image are 0.80 and 0.76~\AA{} for MgCl$_2$, 1.61 and 0.85~\AA{} for PtS$_2$, 1.86 and 1.75~\AA{} for Sn, and 0.49 and 0.57~\AA{} for ZrN. The entropies without and with the image are 2.77 and 2.30~nats for MgCl$_2$, 3.15 and 2.75~nats for PtS$_2$, 3.05 and 1.88~nats for Sn, and 2.15 and 1.70~nats for ZrN.

A second distributional evaluation, which is reported in \supptextref{sec:distributional}, uses the LLMs Qwen3-4B and Gemma-3-4B, which we call the text models, with the LoRA weights obtained in experiment one, seven datasets (all except STEM) and $R=30$. It comprises 56 combinations of a model, a dataset and a prompt constructor, and 560 error histograms.
For each $m$ and $D$ of this second evaluation we use the same 10 randomly chosen test structures with all four prompt constructors.
We sample until 30 outputs can be read as crystals, with at most 60 outputs per structure. In 6 of the 560 cases, all of them for the Raman dataset with the space group in the prompt, the limit of 60 outputs was reached with fewer than 30 such outputs. In all, 72 of the 560 error histograms hold fewer than 30 errors, either for this reason or because an output that AtomBench does not score, for one of the two reasons given above, contributes no error.
The effect of adding information to the prompt is the change in each summary between two prompt constructors that differ only in that information, computed structure by structure and then averaged over the 10 structures; we write these changes as $\Delta \mathbb{E}[F(\mathcal{E})]$ and $\Delta H$.
Adding the experimental input corresponds to $c_{00}\rightarrow c_{01}$ and $c_{10}\rightarrow c_{11}$.
A decrease in both quantities means that the added information moves the sampled structures towards the target and makes their errors more alike.

\clearpage
\suppgroup{Supplementary Text}

\suppsection{Population evaluations}{sec:population}
This section gives the population evaluations of experiments one and two in full.

\suppsubsection{Counts and statistical tests for the four questions}
This subsection gives the numbers of pairs in which each metric improves, the medians and the rank correlations behind the statements of the main text on the first four questions.
Six population evaluations have a ccRMSD above 15~\AA{}, and they raise the means of ccRMSD in table~\ref{tab:appendix_hypotheses}, so the main text compares medians.

For the first question, we compare 48 pairs of population evaluations of the same VLM on the same dataset, one with the experimental input as text ($c_{g1}$) and one with it as an image ($c^{\text{vis}}_{g1}$).
The image gives the higher percentage of structures matched in 25 pairs and the text gives the higher percentage in 22 pairs (one pair is tied), with medians of 30.5\% and 30.7\%, respectively.
The image gives the lower ccRMSD in 34 pairs, with a median of 1.11~\AA{} against 1.16~\AA{} for the text.

For the second question, we compute the Spearman rank correlation between the number of parameters and each metric over all population evaluations of each size ladder, which are 160 for the Qwen3 size ladder and 128 for the Gemma-3 size ladder. Each $P$ value is two-sided and tests the null hypothesis that the two quantities are not correlated, and we call a correlation significant when $P<0.05$.
For ccRMSD the correlation is $-0.30$ for the Qwen3 size ladder ($n=160$, $P=1.4\times10^{-4}$) and $-0.45$ for the Gemma-3 size ladder ($n=128$, $P=7.6\times10^{-8}$).
For the percentage of structures matched it is $+0.15$ for the Qwen3 size ladder ($P=0.053$) and $+0.26$ for the Gemma-3 size ladder ($P=0.003$), so the increase is significant only for the Gemma-3 size ladder.
A least-squares fit of a straight line to the percentage of structures matched against the base-10 logarithm of the number of parameters, over the same population evaluations, gives 6.1 and 9.7 more percentage points of structures matched for each tenfold increase in the number of parameters, for the Qwen3 and Gemma-3 size ladders, respectively.
For each tenfold increase in the number of parameters, the same fit changes ccRMSD by $-0.58$~\AA{} for the Qwen3 size ladder and by $+0.31$~\AA{} for the Gemma-3 size ladder. The six population evaluations with a ccRMSD above 15~\AA{} enter this fit, so for ccRMSD we rely on the rank correlations and not on these two values.

For the third question, we compare 264 pairs of population evaluations that differ only in whether the prompt contains the space group.
The space group raises the percentage of structures matched in 252 pairs (it lowers it in 10) and in at least 90\% of the pairs of every dataset. The median rises from 25.6\% to 44.8\%, and the median change within a pair is $+17.4$ percentage points.
ccRMSD decreases in 151 pairs, and its median goes from 1.25 to 1.18~\AA{}.
The median RMSD of the matched structures goes from 0.096 to 0.102, possibly because the additional structures that are matched with the space group are matched less closely.

\begin{figure}[htbp]
\centering
\includegraphics[width=\linewidth]{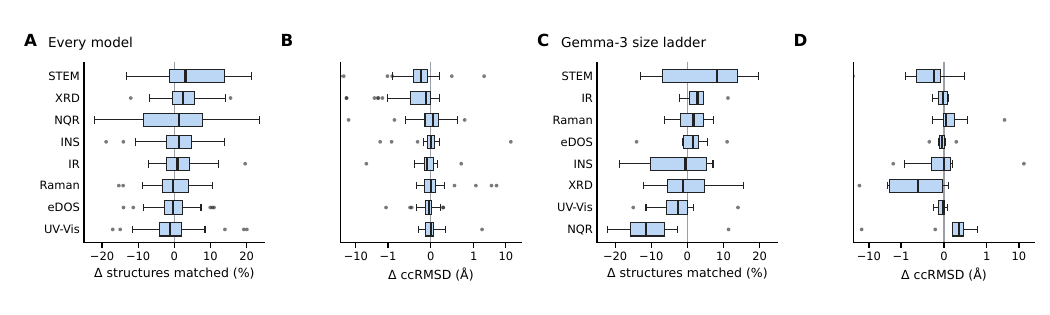}
\caption{\textbf{Change in CSP performance when the experimental input is added to the prompt, for every model and for the Gemma-3 size ladder.} Panels \textbf{A} and \textbf{C} give the change ($\Delta$) in the percentage of test structures matched by \textit{StructureMatcher}, and panels \textbf{B} and \textbf{D} give the change in ccRMSD. Each box-and-whisker plot shows, for one dataset, the pairs of population evaluations of the same model that differ only in whether the prompt contains the experimental input. Panels \textbf{A} and \textbf{B} show the 36 pairs per dataset of every model of experiments one and two ($c_{g0}$ and either $c_{g1}$ or $c^{\text{vis}}_{g1}$), and panels \textbf{C} and \textbf{D} show the eight pairs per dataset of the four models of the Gemma-3 size ladder of experiment one ($c_{g0}$ and $c_{g1}$). The box spans the first to the third quartile, the black line marks the median, the whiskers extend to the furthest pair within 1.5 times the interquartile range, and a dot is a pair beyond the whiskers. In each pair of panels the datasets are ordered by the median change in the percentage of structures matched.}
\label{fig:hypotheses_supplement}
\end{figure}

For the fourth question, we compare 288 pairs of population evaluations that differ only in whether the prompt contains the experimental input, as text or as an image, which are 36 pairs for each dataset (Fig.~\ref{fig:hypotheses_supplement}A and B).
The median change in the percentage of structures matched is $+3.1$ percentage points for STEM and $+2.4$ for XRD, and the median change in ccRMSD is $-0.23$ and $-0.12$~\AA{}.
The median ccRMSD falls from 1.38 to 1.13~\AA{} when the STEM input is included and from 1.57 to 1.30~\AA{} when the XRD pattern is included.
For NQR, IR, Raman, INS, UV-Vis and eDOS, the median change in the percentage of structures matched lies between $-1.3$ and $+1.4$ percentage points, and the median change in ccRMSD is never a decrease of more than 0.09~\AA{}.
Within the five models of the Qwen3 size ladder of experiment one, XRD gives the largest median changes, $+3.3$ percentage points of structures matched and $-0.53$~\AA{} of ccRMSD.
Within the four models of the Gemma-3 size ladder of experiment one, the median changes for XRD are $-1.2$ percentage points and $-0.61$~\AA{}, and STEM gives the largest median gain in the percentage of structures matched, $+8.2$ percentage points (Fig.~\ref{fig:hypotheses_supplement}C and D).

Of the 36 pairs of a dataset, 18 have no space group in the prompt and 18 have it.
Without the space group, the STEM input raises the percentage of structures matched in 17 of the 18 pairs, by a median of 13.2 percentage points, and the next largest median changes are $+3.8$ percentage points for NQR, $+3.3$ for XRD, $+3.2$ for Raman and $+2.2$ for INS.
With the space group, the median change is $-1.1$ percentage points for STEM, $+1.4$ for XRD and $-7.8$ for NQR, and no experimental input has a larger median gain than XRD.
The median change in ccRMSD is $-0.25$~\AA{} for STEM and $-0.07$~\AA{} for XRD without the space group, and $-0.15$~\AA{} for both with it.
Taken over the eight datasets, the experimental input raises the percentage of structures matched in 94 of the 144 pairs without the space group, with a median change of $+2.2$ percentage points, and in 63 of the 144 pairs with the space group, with a median change of $-0.4$ percentage points.

\suppsubsection{Change in CSP performance for every model}
Figure~\ref{fig:hypotheses_supplement} shows the change in CSP performance when the experimental input is added to the prompt, for every model.

\suppsubsection{Summary by question and ccRMSD of every model}
Table~\ref{tab:appendix_hypotheses} gives the full summary of the population evaluations, grouped by the questions investigated, and table~\ref{tab:appendix_ccrmsd_per_model} gives the ccRMSD of every model.

\begin{table}[htbp]
\centering
\footnotesize
\caption{\textbf{Full summary of the population evaluations of experiments one and two, grouped by the questions investigated.} Match is the percentage of test structures matched by \textit{StructureMatcher}, RMSD is the root mean squared displacement of \textit{StructureMatcher} averaged over the matched structures, which is normalized by the cube root of the volume per atom and has no unit, and ccRMSD is defined in the main text. Each row gives the mean and the median of the three metrics over $n$ population evaluations. Each block compares the two settings of $n$ pairs of population evaluations that differ only in the property named in the block, and a pair enters the RMSD columns only if both of its population evaluations have at least one matched structure. The blocks for the single datasets compare prompts with and without the experimental input, and the datasets are ordered by the change in the median ccRMSD when the experimental input is included, with the largest improvement first. The better value of each comparison is shown in bold, except that in the blocks for the single datasets a value is shown in bold only when including the experimental input gives the better value.}
\label{tab:appendix_hypotheses}
\begin{tabular}{llrrrrrrr}
 & & & \multicolumn{2}{c}{Match (\%)} & \multicolumn{2}{c}{RMSD} & \multicolumn{2}{c}{ccRMSD (\AA)} \\
\cmidrule(lr){4-5} \cmidrule(lr){6-7} \cmidrule(lr){8-9}
 & & $n$ & Mean & Median & Mean & Median & Mean & Median \\
\midrule
Space group in the prompt & with & 264 & \textbf{47.8} & \textbf{44.8} & 0.104 & 0.102 & \textbf{1.52} & \textbf{1.18} \\
 & without & 264 & 31.3 & 25.6 & \textbf{0.101} & \textbf{0.096} & 1.59 & 1.25 \\
\midrule
Experimental input as & image & 48 & 38.5 & 30.5 & 0.104 & 0.098 & \textbf{1.16} & \textbf{1.11} \\
 & text & 48 & \textbf{38.8} & \textbf{30.7} & \textbf{0.102} & 0.098 & 1.24 & 1.16 \\
\midrule
\multicolumn{9}{l}{Experimental input in the prompt} \\
\hspace{1em}XRD & with & 36 & \textbf{40.5} & \textbf{42.2} & 0.099 & 0.098 & \textbf{1.32} & \textbf{1.30} \\
 & without & 36 & 38.1 & 38.7 & 0.096 & 0.096 & 2.77 & 1.57 \\
\cmidrule(l{1em}r){1-9}
\hspace{1em}STEM & with & 36 & \textbf{86.3} & \textbf{89.2} & \textbf{0.074} & \textbf{0.071} & \textbf{1.19} & \textbf{1.13} \\
 & without & 36 & 81.5 & 75.0 & 0.084 & 0.092 & 2.87 & 1.38 \\
\cmidrule(l{1em}r){1-9}
\hspace{1em}eDOS & with & 36 & 36.4 & 33.6 & \textbf{0.076} & 0.075 & \textbf{1.27} & \textbf{1.28} \\
 & without & 36 & 36.7 & 34.0 & 0.079 & 0.075 & 1.36 & 1.33 \\
\cmidrule(l{1em}r){1-9}
\hspace{1em}IR & with & 36 & \textbf{29.3} & \textbf{27.7} & 0.131 & \textbf{0.127} & \textbf{1.14} & \textbf{1.09} \\
 & without & 36 & 27.4 & 25.3 & 0.130 & 0.131 & 1.31 & 1.14 \\
\cmidrule(l{1em}r){1-9}
\hspace{1em}UV-Vis & with & 36 & 25.4 & 21.9 & 0.133 & 0.122 & 1.23 & \textbf{1.13} \\
 & without & 36 & 25.9 & 23.8 & 0.123 & 0.119 & 1.19 & 1.15 \\
\cmidrule(l{1em}r){1-9}
\hspace{1em}Raman & with & 36 & 13.0 & 11.9 & \textbf{0.138} & 0.134 & 1.54 & 1.23 \\
 & without & 36 & 13.3 & 13.1 & 0.143 & 0.131 & 1.28 & 1.21 \\
\cmidrule(l{1em}r){1-9}
\hspace{1em}INS & with & 36 & \textbf{47.3} & \textbf{50.1} & \textbf{0.066} & \textbf{0.067} & 1.36 & 0.99 \\
 & without & 36 & 46.9 & 46.1 & 0.069 & 0.069 & 1.03 & 0.96 \\
\cmidrule(l{1em}r){1-9}
\hspace{1em}NQR & with & 36 & \textbf{40.1} & \textbf{40.1} & \textbf{0.104} & 0.104 & \textbf{1.64} & 1.62 \\
 & without & 36 & 40.0 & 34.9 & 0.108 & 0.104 & 2.08 & 1.54 \\
\bottomrule
\end{tabular}

\end{table}

\begin{table}[htbp]
\centering
\caption{\textbf{ccRMSD of every model with the stoichiometry and the experimental input in the prompt.} Values are in \AA{}. The upper part gives the models of the two size ladders of experiment one with the prompt constructor $c_{01}$. The lower part gives the three encoding pairs of experiment two, each an LLM and a VLM, for which the experimental input is given as text ($c_{01}$) or as an image ($c^{\text{vis}}_{01}$). Tables~\ref{tab:appendix_exp1} and~\ref{tab:appendix_exp2} give the metrics of every population evaluation and prompt constructor.}
\label{tab:appendix_ccrmsd_per_model}
{\small
\resizebox{\textwidth}{!}{\begin{tabular}{llrrrrrrrr}
Model & Input as & NQR & IR & Raman & INS & UV-Vis & eDOS & XRD & STEM \\
\midrule
Qwen3-0.6B & text & 1.60 & 2.08 & 2.33 & 0.89 & 3.16 & 1.31 & 1.69 & 1.35 \\
Qwen3-1.7B & text & 1.57 & 1.22 & 1.43 & 0.95 & 1.57 & 1.22 & 1.60 & 1.53 \\
Qwen3-4B & text & 1.37 & 1.15 & 1.21 & 0.86 & 1.32 & 1.15 & 0.84 & 1.73 \\
Qwen3-8B & text & 1.46 & 1.00 & 1.30 & 0.77 & 1.24 & 1.28 & 1.45 & 1.14 \\
Qwen3-14B & text & 1.39 & 1.17 & 1.19 & 0.73 & 1.24 & 1.11 & 1.44 & 1.06 \\
\addlinespace
Gemma-3-270M & text & 2.27 & 1.28 & 4.90 & 1.20 & 1.38 & 1.35 & 1.77 & 2.31 \\
Gemma-3-1B & text & 1.44 & 1.22 & 1.33 & 15.10 & 1.28 & 1.22 & 1.72 & 1.26 \\
Gemma-3-4B & text & 1.69 & 1.07 & 1.22 & 1.55 & 1.16 & 1.18 & 1.81 & 1.12 \\
Gemma-3-12B & text & 2.03 & 1.07 & 1.00 & 0.71 & 1.06 & 1.20 & 0.74 & 1.00 \\
\midrule
Qwen3-8B & text & 1.52 & 0.93 & 1.25 & 1.13 & 1.11 & 1.29 & 1.09 & 0.96 \\
Qwen3-VL-8B-Instruct & text & 1.63 & 1.16 & 1.18 & 1.00 & 1.18 & 1.33 & 1.13 & 1.26 \\
Qwen3-VL-8B-Instruct & image & 1.37 & 1.06 & 1.03 & 0.97 & 0.96 & 1.28 & 1.02 & 1.03 \\
\addlinespace
Llama-3.1-8B-Instruct & text & 1.65 & 1.03 & 1.34 & 1.04 & 1.03 & 1.29 & 1.35 & 1.04 \\
Llama-3.2-11B-Vision-Instruct & text & 1.49 & 1.12 & 1.16 & 1.02 & 1.10 & 1.37 & 1.31 & 0.95 \\
Llama-3.2-11B-Vision-Instruct & image & 1.57 & 1.24 & 1.20 & 1.01 & 1.12 & 1.35 & 1.25 & 1.17 \\
\addlinespace
Mistral-Nemo-Instruct-2407 & text & 1.65 & 1.00 & 1.05 & 1.03 & 1.12 & 1.68 & 1.28 & 1.19 \\
Pixtral-12B-2409 & text & 1.71 & 1.02 & 1.19 & 1.14 & 1.06 & 1.33 & 1.37 & 0.99 \\
Pixtral-12B-2409 & image & 1.41 & 1.03 & 1.34 & 1.08 & 1.05 & 1.42 & 1.24 & 1.33 \\
\bottomrule
\end{tabular}
}}
\end{table}

\begin{figure}[htbp]
\centering
\includegraphics[height=0.6\textheight]{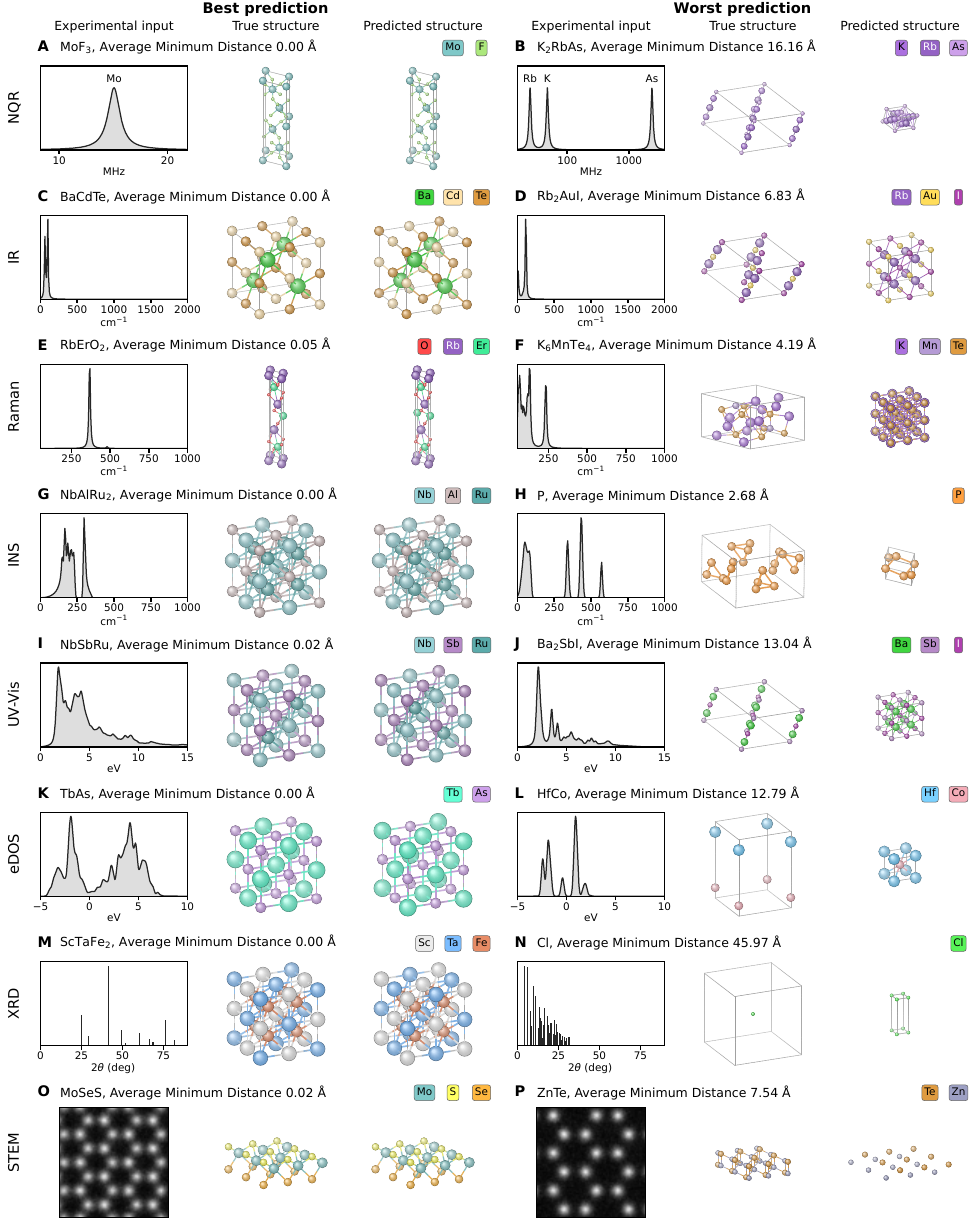}
\caption{\textbf{Best and worst crystal structure predictions of one model on each dataset.} Each row shows one dataset, with the test material of the lowest reconstruction error on the left and that of the highest reconstruction error among the scored predictions on the right. All predictions were made by Qwen3-8B, which was fine-tuned separately on each dataset in experiment one with the stoichiometry and the experimental input in the prompt and without the space group. Each half shows the experimental input, the true structure and the predicted structure, and the line above them gives the chemical formula and the reconstruction error (the average minimum distance). The model received the experimental input as text, and the figure shows the full pattern or image from which this text was made. NQR lines are drawn as Lorentzians of equal height, because the dataset contains no intensities. The dashed lines mark one unit cell. Two structures can look different at zero error, because the origin of the unit cell is arbitrary. In panel \textbf{F}, the predicted structure contains atoms at identical positions. The true structures of panels \textbf{B}, \textbf{D}, \textbf{J}, \textbf{L} and \textbf{N} are sparse, with more than 200~\AA$^3$ per atom.}
\label{fig:best_worst}
\end{figure}

\suppsubsection{Best and worst predictions}
Figure~\ref{fig:best_worst} shows the best and the worst crystal structure prediction of one model on each dataset.

\suppsubsection{AtomBench metrics of every population evaluation}
Tables~\ref{tab:appendix_exp1} and~\ref{tab:appendix_exp2} give every AtomBench metric of every population evaluation of experiments one and two.

\clearpage
{\fontfamily{bch}\fontsize{5.6}{7.6}\selectfont
\setlength{\tabcolsep}{1.1pt}
\begin{longtable}{rlllrrrrrrrrrrrrrrrrrr}
\caption{\textbf{AtomBench metrics of every population evaluation of experiment one.} Each row is one combination of a model of the two size ladders, a prompt constructor $c_{gx}$ ($g$ states whether the space group is in the prompt, and $x$ states whether the experimental input is in the prompt) and a dataset. No. numbers the rows. Train/Test/Val gives the numbers of training, test and validation structures. Steps is the number of training steps of the model that generated the test predictions, which is the model with the lowest ccRMSD among the validation checks during training. $N_{\text{scored}}$ is the number of test structures whose prediction is scored (\methodsref). ccRMSD is in \AA{}. RMSD is the normalized \textit{StructureMatcher} root mean squared displacement, which has no unit, averaged over the $N_{\text{match}}$ matched structures. MAE is the mean absolute error of each lattice parameter (\AA{} for $a$, $b$, $c$ and degrees for $\alpha$, $\beta$, $\gamma$), and KLD is the Kullback-Leibler divergence between the target and predicted values of that lattice parameter (\methodsref). A hyphen marks a value that does not exist, which happens for RMSD when no structure is matched.}\label{tab:appendix_exp1} \\
\toprule
 &  &  &  &  &  &  &  &  &  & \multicolumn{6}{c}{MAE} & \multicolumn{6}{c}{KLD} \\
No. & Model & Prompt & Dataset & Train/Test/Val & Steps & $N_{\text{scored}}$ & ccRMSD & RMSD & $N_{\text{match}}$ & $a$ & $b$ & $c$ & $\alpha$ & $\beta$ & $\gamma$ & $a$ & $b$ & $c$ & $\alpha$ & $\beta$ & $\gamma$ \\
\midrule
\endfirsthead
\toprule
 &  &  &  &  &  &  &  &  &  & \multicolumn{6}{c}{MAE} & \multicolumn{6}{c}{KLD} \\
No. & Model & Prompt & Dataset & Train/Test/Val & Steps & $N_{\text{scored}}$ & ccRMSD & RMSD & $N_{\text{match}}$ & $a$ & $b$ & $c$ & $\alpha$ & $\beta$ & $\gamma$ & $a$ & $b$ & $c$ & $\alpha$ & $\beta$ & $\gamma$ \\
\midrule
\endhead
\bottomrule
\endfoot
1 & Qwen3-0.6B & $c_{00}$ & NQR & 8{,}769/1{,}097/1{,}096 & 6{,}028 & 1{,}095 & 1.63 & 0.10 & 360 & 0.55 & 0.81 & 1.52 & 12.6 & 10.5 & 13.5 & 0.032 & 0.035 & 0.055 & 0.025 & 0.019 & 0.032 \\
2 & Qwen3-0.6B & $c_{00}$ & IR & 3{,}844/481/480 & 1{,}440 & 480 & 1.37 & 0.18 & 70 & 0.66 & 0.95 & 2.86 & 14.5 & 14.3 & 22.0 & 0.022 & 0.033 & 0.115 & 0.028 & 0.030 & 0.059 \\
3 & Qwen3-0.6B & $c_{00}$ & Raman & 4{,}059/508/507 & 8{,}890 & 503 & 1.16 & 0.12 & 72 & 0.70 & 1.00 & 2.36 & 12.5 & 11.7 & 13.8 & 0.022 & 0.026 & 0.073 & 0.026 & 0.022 & 0.033 \\
4 & Qwen3-0.6B & $c_{00}$ & INS & 11{,}395/1{,}425/1{,}424 & 3{,}560 & 1{,}423 & 1.00 & 0.06 & 466 & 0.54 & 0.76 & 1.53 & 14.4 & 13.6 & 16.0 & 0.019 & 0.028 & 0.065 & 0.033 & 0.031 & 0.043 \\
5 & Qwen3-0.6B & $c_{00}$ & UV-Vis & 5{,}644/707/705 & 5{,}632 & 707 & 1.34 & 0.12 & 149 & 0.75 & 1.02 & 2.19 & 14.5 & 13.7 & 17.3 & 0.027 & 0.031 & 0.075 & 0.030 & 0.028 & 0.041 \\
6 & Qwen3-0.6B & $c_{00}$ & eDOS & 12{,}800/1{,}600/1{,}600 & 4{,}800 & 1{,}598 & 1.29 & 0.06 & 427 & 0.69 & 0.91 & 2.03 & 15.3 & 13.2 & 16.0 & 0.026 & 0.032 & 0.092 & 0.034 & 0.029 & 0.041 \\
7 & Qwen3-0.6B & $c_{00}$ & XRD & 12{,}800/1{,}600/1{,}600 & 15{,}600 & 1{,}596 & 21.04 & 0.08 & 546 & 0.85 & 1.03 & 1.99 & 12.2 & 9.8 & 13.3 & 0.082 & 0.085 & 0.130 & 0.026 & 0.021 & 0.032 \\
8 & Qwen3-0.6B & $c_{00}$ & STEM & 2{,}805/352/350 & 6{,}318 & 350 & 1.48 & 0.10 & 254 & 0.28 & 0.31 & 0.59 & 0.0 & 0.0 & 7.2 & 0.007 & 0.008 & 0.002 & 0.000 & 0.000 & 0.008 \\
\end{longtable}

\begin{longtable}{rllllrrrrrrrrrrrrrrrrrr}
\caption{\textbf{AtomBench metrics of every population evaluation of experiment two.} Each row is one combination of a model of the three encoding pairs, the way in which the experimental input is given (as text or as an image), a prompt constructor and a dataset. No. numbers the rows. Train/Test/Val gives the numbers of training, test and validation structures. Steps is the number of training steps of the model that generated the test predictions, which is the model with the lowest ccRMSD among the validation checks during training. $N_{\text{scored}}$ is the number of test structures whose prediction is scored (\methodsref). ccRMSD is in \AA{}. RMSD is the normalized \textit{StructureMatcher} root mean squared displacement, which has no unit, averaged over the $N_{\text{match}}$ matched structures. MAE is the mean absolute error of each lattice parameter (\AA{} for $a$, $b$, $c$ and degrees for $\alpha$, $\beta$, $\gamma$), and KLD is the Kullback-Leibler divergence between the target and predicted values of that lattice parameter (\methodsref). A hyphen marks a value that does not exist, which happens for RMSD when no structure is matched.}\label{tab:appendix_exp2} \\
\toprule
 &  &  &  &  &  &  &  &  &  &  & \multicolumn{6}{c}{MAE} & \multicolumn{6}{c}{KLD} \\
No. & Model & Input as & Prompt & Dataset & Train/Test/Val & Steps & $N_{\text{scored}}$ & ccRMSD & RMSD & $N_{\text{match}}$ & $a$ & $b$ & $c$ & $\alpha$ & $\beta$ & $\gamma$ & $a$ & $b$ & $c$ & $\alpha$ & $\beta$ & $\gamma$ \\
\midrule
\endfirsthead
\toprule
 &  &  &  &  &  &  &  &  &  &  & \multicolumn{6}{c}{MAE} & \multicolumn{6}{c}{KLD} \\
No. & Model & Input as & Prompt & Dataset & Train/Test/Val & Steps & $N_{\text{scored}}$ & ccRMSD & RMSD & $N_{\text{match}}$ & $a$ & $b$ & $c$ & $\alpha$ & $\beta$ & $\gamma$ & $a$ & $b$ & $c$ & $\alpha$ & $\beta$ & $\gamma$ \\
\midrule
\endhead
\bottomrule
\endfoot
1 & Qwen3-8B & text & $c_{00}$ & NQR & 2{,}805/352/350 & 3{,}510 & 352 & 1.54 & 0.11 & 83 & 0.67 & 0.96 & 1.70 & 12.7 & 10.4 & 14.2 & 0.029 & 0.037 & 0.055 & 0.022 & 0.018 & 0.030 \\
2 & Qwen3-8B & text & $c_{10}$ & NQR & 2{,}805/352/350 & 3{,}510 & 351 & 1.52 & 0.14 & 181 & 0.61 & 0.76 & 1.42 & 7.7 & 6.1 & 6.2 & 0.030 & 0.029 & 0.048 & 0.014 & 0.012 & 0.012 \\
3 & Qwen3-8B & text & $c_{01}$ & NQR & 2{,}805/352/350 & 4{,}212 & 350 & 1.52 & 0.13 & 79 & 0.66 & 0.93 & 1.92 & 13.8 & 11.5 & 14.8 & 0.029 & 0.038 & 0.056 & 0.026 & 0.021 & 0.036 \\
4 & Qwen3-8B & text & $c_{11}$ & NQR & 2{,}805/352/350 & 2{,}106 & 351 & 2.09 & 0.13 & 132 & 0.83 & 1.03 & 2.01 & 7.6 & 6.7 & 6.8 & 0.046 & 0.043 & 0.071 & 0.014 & 0.013 & 0.013 \\
5 & Qwen3-8B & text & $c_{00}$ & IR & 2{,}805/352/350 & 9{,}126 & 352 & 1.03 & 0.09 & 82 & 0.58 & 0.71 & 1.83 & 13.9 & 12.1 & 17.7 & 0.022 & 0.023 & 0.055 & 0.030 & 0.025 & 0.046 \\
6 & Qwen3-8B & text & $c_{10}$ & IR & 2{,}805/352/350 & 7{,}020 & 351 & 1.09 & 0.10 & 127 & 0.50 & 0.58 & 1.34 & 7.2 & 6.7 & 8.1 & 0.017 & 0.017 & 0.031 & 0.014 & 0.013 & 0.018 \\
7 & Qwen3-8B & text & $c_{01}$ & IR & 2{,}805/352/350 & 9{,}828 & 350 & 0.93 & 0.13 & 97 & 0.53 & 0.62 & 1.66 & 12.6 & 10.9 & 15.0 & 0.017 & 0.017 & 0.040 & 0.026 & 0.022 & 0.037 \\
8 & Qwen3-8B & text & $c_{11}$ & IR & 2{,}805/352/350 & 9{,}126 & 351 & 1.03 & 0.12 & 137 & 0.47 & 0.57 & 1.36 & 7.0 & 5.6 & 8.1 & 0.012 & 0.014 & 0.028 & 0.014 & 0.012 & 0.019 \\
\end{longtable}

}

\clearpage
\suppsection{Distributional evaluation of the text models}{sec:distributional}
This section reports the distributional evaluation of the two text models with roughly 4 billion parameters, Qwen3-4B and Gemma-3-4B, with the LoRA weights obtained in experiment one. For each model, each of seven datasets (all except STEM) and each prompt constructor, and for each of 10 test structures, we sample 30 predicted crystals and collect their reconstruction errors into an error histogram. We report the changes $\Delta \mathbb{E}[F(\mathcal{E})]$ and $\Delta H$ when the experimental input is added to the prompt, averaged over the 10 structures (\methodsref, and tables~\ref{tab:appendix_exp3} and~\ref{tab:exp3}).

The XRD pattern produces the largest decrease in entropy in three of the four combinations of model and space group setting (table~\ref{tab:exp3}).
For Qwen3-4B it lowers the mean error by 0.33~\AA{} and the entropy by 0.67 when the space group is absent from the prompt, with a lower mean error for all 10 structures, and by 0.22~\AA{} and 0.73 when the space group is present.
For Gemma-3-4B the XRD pattern lowers the mean error by 0.10~\AA{} and the entropy by 0.66 when the space group is present, but raises them by 0.52~\AA{} and 0.72 when it is absent.
IR is the only experimental input that lowers both quantities for both models with and without the space group, by 0.08 to 0.95~\AA{} in mean error and 0.06 to 0.43 in entropy.
For NQR, Raman, INS, UV-Vis and eDOS the signs of the changes differ between the two models or between prompts with and without the space group.
With 10 structures per setting these averages are sensitive to individual structures, so we draw no general conclusion about the experimental inputs from this evaluation.
It agrees with the population evaluations in one respect, which is that the benefit of the XRD pattern depends on the model. In both kinds of evaluation the XRD pattern improves every quantity that we report for the Qwen3 models, and for the Gemma-3 models it improves some quantities and worsens others (\supptextref{sec:population}).

\begin{table}[htbp]
\centering
\footnotesize
\caption{Mean error $\mathbb{E}[F(\mathcal{E})]$ (\AA{}) and Shannon entropy $H$ of the error histograms of the distributional evaluation of the text models, for each model, dataset and prompt constructor $c_{gx}$ ($g$: space group in the prompt, $x$: experimental input in the prompt). Each value is the average over 10 test structures, and each error histogram holds up to 30 sampled predictions with a bin width of 0.1~\AA{} (\methodsref).}
\label{tab:appendix_exp3}
\begin{tabular}{llrrrrrrrr}
\toprule
 & & \multicolumn{2}{c}{$c_{00}$} & \multicolumn{2}{c}{$c_{10}$} & \multicolumn{2}{c}{$c_{01}$} & \multicolumn{2}{c}{$c_{11}$} \\
Model & Modality & $\mathbb{E}[F(\mathcal{E})]$ & $H$ & $\mathbb{E}[F(\mathcal{E})]$ & $H$ & $\mathbb{E}[F(\mathcal{E})]$ & $H$ & $\mathbb{E}[F(\mathcal{E})]$ & $H$ \\
\midrule
Qwen3-4B & NQR & 0.83 & 2.26 & 0.50 & 1.75 & 0.90 & 2.30 & 0.50 & 1.74 \\
Qwen3-4B & IR & 1.23 & 2.67 & 2.29 & 2.64 & 1.15 & 2.47 & 1.33 & 2.58 \\
Qwen3-4B & Raman & 1.39 & 2.51 & 1.21 & 2.33 & 1.34 & 2.56 & 1.86 & 2.52 \\
Qwen3-4B & INS & 0.80 & 2.04 & 0.72 & 2.10 & 0.75 & 2.22 & 0.63 & 1.86 \\
Qwen3-4B & UV-Vis & 0.94 & 2.32 & 1.54 & 2.71 & 1.19 & 2.53 & 0.99 & 2.39 \\
Qwen3-4B & eDOS & 0.71 & 1.97 & 0.81 & 2.21 & 0.70 & 2.13 & 0.70 & 1.99 \\
Qwen3-4B & XRD & 0.76 & 2.13 & 0.56 & 1.90 & 0.44 & 1.47 & 0.34 & 1.17 \\
\addlinespace
Gemma-3-4B & NQR & 0.55 & 1.44 & 0.87 & 2.34 & 1.03 & 2.47 & 1.18 & 2.54 \\
Gemma-3-4B & IR & 0.91 & 2.22 & 1.11 & 2.52 & 0.72 & 1.79 & 0.96 & 2.38 \\
Gemma-3-4B & Raman & 1.17 & 2.36 & 1.18 & 2.42 & 1.46 & 2.62 & 1.21 & 2.38 \\
Gemma-3-4B & INS & 0.80 & 2.25 & 0.78 & 1.97 & 0.62 & 1.70 & 0.69 & 1.89 \\
Gemma-3-4B & UV-Vis & 0.87 & 2.09 & 0.95 & 2.32 & 1.09 & 2.42 & 0.84 & 2.12 \\
Gemma-3-4B & eDOS & 1.44 & 2.28 & 1.03 & 2.35 & 0.84 & 2.25 & 0.88 & 2.27 \\
Gemma-3-4B & XRD & 0.69 & 1.90 & 0.49 & 1.79 & 1.21 & 2.62 & 0.39 & 1.13 \\
\bottomrule
\end{tabular}

\end{table}

\begin{table}[htbp]
\centering
\caption{{Change in the error histograms when the experimental input is added to the prompt, in the distributional evaluation of the text models.} $\Delta\mathbb{E}[F(\mathcal{E})]$ is the change in the mean error (\AA{}) and $\Delta H$ the change in the Shannon entropy, each computed structure by structure and averaged over 10 test structures. Rows marked ``no'' compare $c_{00}$ with $c_{01}$ and rows marked ``yes'' compare $c_{10}$ with $c_{11}$. Negative values are improvements.}
\label{tab:exp3}
\resizebox{\textwidth}{!}{\begin{tabular}{lllrrrrrrr}
\toprule
Model & Space group & & NQR & IR & Raman & INS & UV-Vis & eDOS & XRD \\
\midrule
Qwen3-4B & no & $\Delta\mathbb{E}[F(\mathcal{E})]$ & $+0.07$ & $-0.08$ & $-0.05$ & $-0.05$ & $+0.25$ & $-0.01$ & $-0.33$ \\
Qwen3-4B & no & $\Delta H$ & $+0.04$ & $-0.20$ & $+0.05$ & $+0.17$ & $+0.22$ & $+0.16$ & $-0.67$ \\
Qwen3-4B & yes & $\Delta\mathbb{E}[F(\mathcal{E})]$ & $0.00$ & $-0.95$ & $+0.66$ & $-0.09$ & $-0.56$ & $-0.11$ & $-0.22$ \\
Qwen3-4B & yes & $\Delta H$ & $-0.01$ & $-0.06$ & $+0.18$ & $-0.24$ & $-0.32$ & $-0.21$ & $-0.73$ \\
\addlinespace
Gemma-3-4B & no & $\Delta\mathbb{E}[F(\mathcal{E})]$ & $+0.48$ & $-0.19$ & $+0.29$ & $-0.18$ & $+0.22$ & $-0.60$ & $+0.52$ \\
Gemma-3-4B & no & $\Delta H$ & $+1.03$ & $-0.43$ & $+0.26$ & $-0.55$ & $+0.33$ & $-0.02$ & $+0.72$ \\
Gemma-3-4B & yes & $\Delta\mathbb{E}[F(\mathcal{E})]$ & $+0.31$ & $-0.15$ & $+0.03$ & $-0.09$ & $-0.12$ & $-0.15$ & $-0.10$ \\
Gemma-3-4B & yes & $\Delta H$ & $+0.20$ & $-0.15$ & $-0.04$ & $-0.08$ & $-0.20$ & $-0.08$ & $-0.66$ \\
\bottomrule
\end{tabular}
}
\end{table}

\suppsection{Record of the runs}{sec:runs}
This section holds the record of the runs of experiment one, of experiment two and of the distributional evaluation of the text models. Table~\ref{tab:appendix_progress} gives the number of complete runs of each model. The number of structures in each dataset and split is given in table~\ref{tab:appendix_splits}, and every AtomBench metric of every population evaluation is given in tables~\ref{tab:appendix_exp1} and~\ref{tab:appendix_exp2}.

\begin{table}[htbp]
\centering
\caption{\textbf{Runs of each experiment.} Each row gives one model of one experiment, the form in which the experimental input is given, and the number of complete runs out of the number of planned runs. A run of experiment one or experiment two is one population evaluation, which is one combination of a model, a dataset and a prompt constructor, and it is complete when it holds one prediction or one recorded failure for every test structure. A recorded failure is a generated text that cannot be read as a crystal or, in 20 runs of the Gemma-3 size ladder, a test structure whose batch failed during generation (\methodsref). A vision model with the experimental input as an image has 16 runs, because its runs without the experimental input would repeat the runs of the same model with text. A run of the distributional evaluation of the text models samples structures for 10 test structures of one dataset with one prompt constructor, and that evaluation covers seven datasets. The table does not list experiment three, which samples predictions of two fine-tuned instances of Qwen3-VL-8B for four test structures.}
\label{tab:appendix_progress}
{\small
\begin{tabular}{lllr}
\toprule
Experiment & Model & Experimental input as & Complete runs \\
\midrule
One & Qwen3-0.6B & text & 32 of 32 \\
One & Qwen3-1.7B & text & 32 of 32 \\
One & Qwen3-4B & text & 32 of 32 \\
One & Qwen3-8B & text & 32 of 32 \\
One & Qwen3-14B & text & 32 of 32 \\
One & Gemma-3-270M & text & 32 of 32 \\
One & Gemma-3-1B & text & 32 of 32 \\
One & Gemma-3-4B & text & 32 of 32 \\
One & Gemma-3-12B & text & 32 of 32 \\
One & all models &  & 288 of 288 \\
\midrule
Two & Qwen3-8B & text & 32 of 32 \\
Two & Qwen3-VL-8B-Instruct & text & 32 of 32 \\
Two & Qwen3-VL-8B-Instruct & image & 16 of 16 \\
Two & Llama-3.1-8B-Instruct & text & 32 of 32 \\
Two & Llama-3.2-11B-Vision-Instruct & text & 32 of 32 \\
Two & Llama-3.2-11B-Vision-Instruct & image & 16 of 16 \\
Two & Mistral-Nemo-Instruct-2407 & text & 32 of 32 \\
Two & Pixtral-12B-2409 & text & 32 of 32 \\
Two & Pixtral-12B-2409 & image & 16 of 16 \\
Two & all models &  & 240 of 240 \\
\midrule
\multicolumn{4}{l}{Distributional evaluation of the text models} \\
 & Qwen3-4B & text & 28 of 28 \\
 & Gemma-3-4B & text & 28 of 28 \\
 & all models &  & 56 of 56 \\
\bottomrule
\end{tabular}
}
\end{table}

\end{document}